\documentclass[journal,twocolumn,10pt]{IEEEtran}
\pdfoutput=1
\usepackage[utf8]{inputenc}
\usepackage[T1]{fontenc}
\usepackage{amsmath,amssymb,amsfonts,amsthm}
\usepackage{bm}
\usepackage{graphicx}
\usepackage{booktabs}
\usepackage{multirow}
\usepackage{array}
\usepackage{cite}
\usepackage{url}
\usepackage{xcolor}
\usepackage{algorithm}
\usepackage{algorithmic}
\usepackage{microtype}
\usepackage[hidelinks]{hyperref}

\newtheorem{proposition}{Proposition}

\newcommand{\bxi}{\boldsymbol{\xi}}

\newcommand{\bpsi}{\boldsymbol{\psi}}
\newcommand{\bLambda}{\boldsymbol{\Lambda}}
\newcommand{\cG}{\mathcal{G}}
\newcommand{\cV}{\mathcal{V}}
\newcommand{\cE}{\mathcal{E}}
\newcommand{\cC}{\mathcal{C}}
\newcommand{\cP}{\mathcal{P}}

\newcommand{\PhySheafMeanParams}{30,183}

\newcommand{\OrthNSDMeanParams}{308,037}
\newcommand{\PhySheafMeanIDFOne}{70.79\%}
\newcommand{\PhySheafMCRMeanIDFOne}{71.18\%}
\newcommand{\OrthNSDMeanIDFOne}{64.88\%}
\newcommand{\PhySheafMeanSpoof}{94.99\%}
\newcommand{\PhySheafMCRMeanSpoof}{95.09\%}
\newcommand{\OrthNSDMeanSpoof}{94.10\%}
\newcommand{\PhySheafMeanRogue}{76.45\%}

\newcommand{\OrthNSDMeanRogue}{56.88\%}
\newcommand{\PhySheafGPULatMs}{41.99}
\newcommand{\PhySheafCPULatMs}{27.63}
\newcommand{\OrthNSDGPULatMs}{18.07}
\newcommand{\HGTGPULatMs}{15.52}

\begin{document}

\title{Orthogonal Dual-Stalk White-Box Cellular Sheaf Networks for Joint IoT Emitter Authentication, Spoofing Defense, and Spatial Sensing}

\author{Fengchong~Yao, Hailin~Deng, Yanxin~Peng, and Jianbing~Li%
\thanks{This work was supported in part by the National Natural Science Foundation of China (NSFC) under Grant 62301609, and in part by the Youth Talent Support Project under Grant 2024-JCJQ-QT-018. \textit{(Corresponding author: Jianbing Li.)}}%
\thanks{Fengchong Yao, Hailin Deng, Yanxin Peng, and Jianbing Li are with the School of Information Systems Engineering, Information Engineering University, Zhengzhou 450001, China (e-mail: \mbox{phoenixly@126.com}; \mbox{hailindeng@outlook.com}; \mbox{pyx13068333419@163.com}; \mbox{li\_jb@126.com}).}%
\thanks{This work has been submitted to the IEEE for possible publication. Copyright may be transferred without notice, after which this version may no longer be accessible.}}

\markboth{PREPRINT}{YAO \MakeLowercase{\textit{et al.}}: ORTHOGONAL DUAL-STALK WHITE-BOX CELLULAR SHEAF NETWORKS FOR JOINT IOT SECURITY AND SENSING}

\maketitle

\begin{abstract}
Distributed Internet of Things (IoT) infrastructures---spanning Cell-Free access-point (AP) networks and coherent antenna gateways---form non-Euclidean bipartite wireless graphs. However, Graph Representation Learning (GRL) for joint physical-layer authentication, spoofing defense, and spatial sensing faces three obstacles: static position shortcuts, homophilic corruption under Medium Access Control (MAC) spoofing and asynchronous AP oscillators, and overparameterization with open-set collapse in black-box neural sheaves. We propose \textbf{PhySheaf}, a white-box cellular sheaf framework modeling multipath coupling, oscillator offsets, and MAC spoofing via orthogonal subspace splitting, vertex-anchored gauge trivialization, and coboundary jumps. A closed-form QR--Wiener stem (zero learned weights) partitions each preamble into orthogonal hardware and spatial stalks, on which cohomological unfolding strips drift-invariant 1-cochain oscillator offsets, applies per-AP Givens alignment, and severs forged links via tri-coboundary gating. Bidirectional readout shields unseen-device forward-Friis maximum a posteriori (MAP) trilateration, cancels unknown EIRP bias via unlabeled hardware affinity, and executes nullspace-identifiable unbalanced Dustbin--Sinkhorn transport without convolutions or BatchNorm, requiring only 25.0K--42.1K parameters (7.7x--12.2x fewer than O(d)-NSD). Across five benchmarks against 10 published GRL baselines and two controls over five seeds, PhySheaf boosts mean identification Macro-F1 by +5.9\% (+6.3\% with repulsion) and open-set AUROC by +19.6\% over O(d)-NSD, cuts AP-outage localization RMSE by 2.19--2.34~m below all published GRL baselines, and raises regime F1 by +12.8\% (+15.2\% with repulsion) over HGT. Standalone code will be released upon acceptance.
\end{abstract}


\section{Introduction}
\label{sec:intro}

\IEEEPARstart{Z}{ero-trust} physical-layer security and integrated sensing and communications (ISAC) have emerged as foundational pillars of next-generation distributed Internet of Things (IoT) networks \cite{danev2012physical, jagannath2022comprehensive, liu2022integrated, ngo2017cell}. Rather than relying solely on cryptographic credentials that are vulnerable to key theft and Medium Access Control (MAC) address spoofing \cite{brik2008wireless, sheng2008detecting, xiao2009channel}, radio-frequency fingerprinting (RFFI)---also termed specific emitter identification (SEI)---authenticates low-cost wireless transceivers directly from silicon-level analog imperfections in power amplifiers (PAs), quadrature I/Q mixers, and local crystal oscillators (LOs) \cite{morgan2006generalized, valkama2001advanced, shen2022towards, hanna2022wisig}. Simultaneously, distributed multi-access-point (AP) Cell-Free WLANs and coherent multi-antenna edge gateways observe rich spatial propagation cues (received signal strength, multipath delay profiles, and multi-antenna wavefront dispersion) capable of localizing IoT assets and tracking indoor mobility without dedicated positioning tags \cite{zafari2019survey, kotaru2015spotfi, xiong2013securearray}.

\begin{figure}[!t]
    \centering
    \includegraphics[width=\columnwidth]{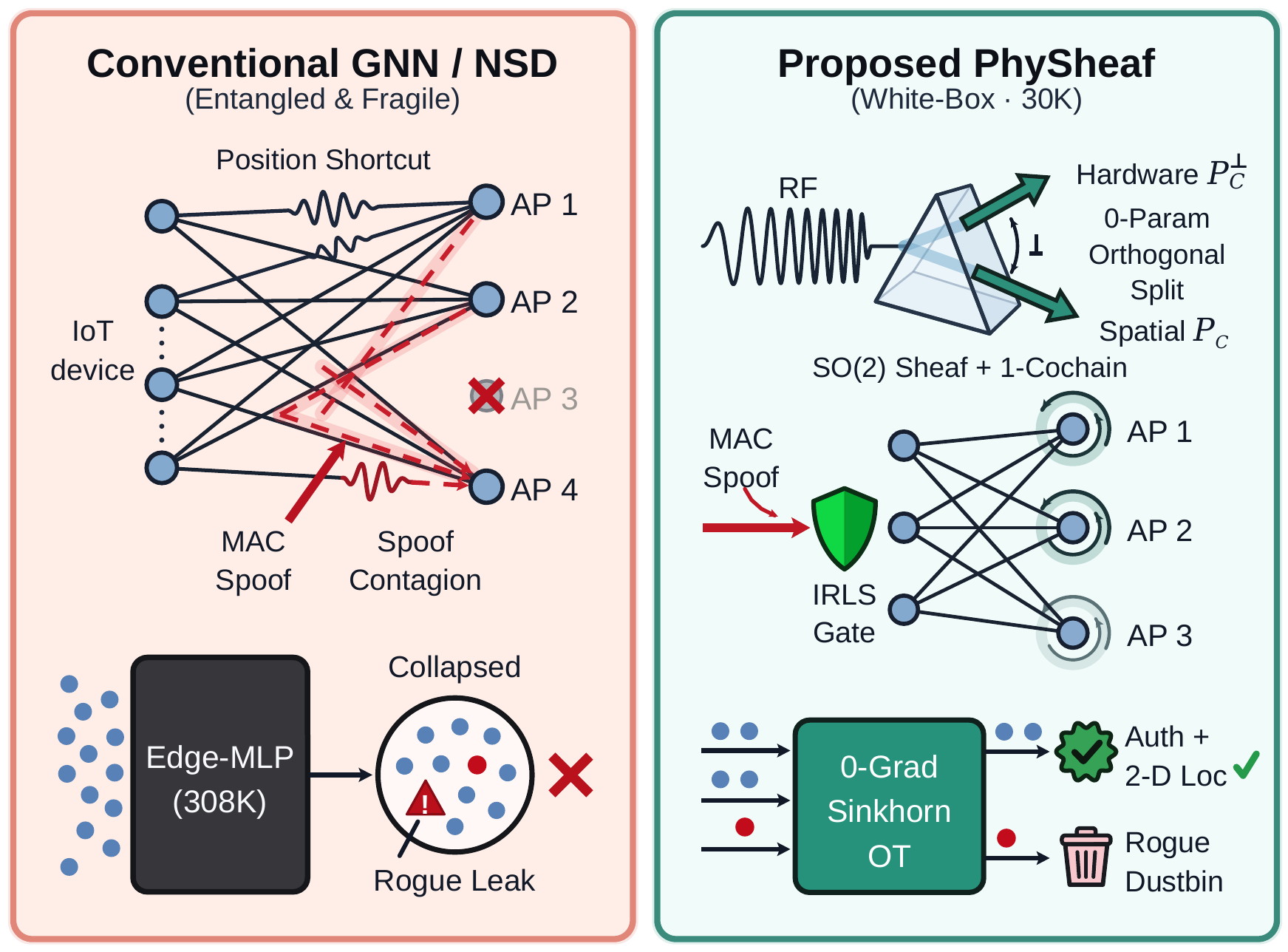}
    \caption{Conceptual contrast on dynamic wireless IoT bipartite graphs $\cG_t=(\cV_{\mathrm{tx}}, \cV_{\mathrm{ap}}, \cE_t)$. \textbf{Left:} Entangled GNNs and black-box neural sheaves (\texttt{NSD}) suffer from static position shortcuts, heterophilic MAC-spoofing contagion, AP hardware outages, and $308\mathrm{K}$-parameter open-set rogue leakage. \textbf{Right:} \texttt{PhySheaf} ($30\mathrm{K}$ mean parameters) unites a zero-parameter orthogonal dual-stalk split ($\cP_{\cC}^\perp \perp \cP_{\cC}$), $SO(2)^{d/2}$ sheaf + $1$-cochain calibration with a pre-aggregation IRLS spoofing shield, and zero-gradient Dustbin--Sinkhorn optimal transport.}
    \label{fig:scenario}
\end{figure}

Crucially, unlike prior wireless machine learning studies that construct artificial cosine-similarity $k$-nearest-neighbor ($k$-NN) graphs over isolated single-receiver packets, real multi-AP IoT deployments are \emph{natively governed by dynamic non-Euclidean bipartite wireless graphs} $\cG_t = (\cV_{\mathrm{tx}}, \cV_{\mathrm{ap}}, \cE_t)$ \cite{shen2021graph, eisen2020optimal, he2021overview}, as illustrated in Fig.~\ref{fig:scenario}. In each snapshot, edges $e=(u,v) \in \cE_t$ represent active electromagnetic links connecting IoT transmitters $u \in \cV_{\mathrm{tx}}$ to sparse subsets of receiving APs or antenna elements $v \in \cV_{\mathrm{ap}}$. Operating an autonomous edge security plane on $\cG_t$ demands solving \emph{four coupled graph inference tasks concurrently} in a single zero-gradient target pass: (T1) cross-domain emitter authentication across multi-week temporal drift, sparse Cell-Free AP association ($k \in \{2,3,4\}$), and unexpected AP hardware outages (e.g., $4\to 3$ AP failure); (T2) edge-level MAC-spoofing localization when an adversary forges a legitimate node's MAC address and injects heterophilic links into its bipartite star; (T3) node-level open-set rejection of newly arrived unregistered transmitters \cite{hanna2021openset, yang2025openrfi}; and (T4) device-disjoint inductive spatial sensing---meter-level $2$-D trilateration on multi-AP grids or line-of-sight/non-line-of-sight/mobile (\texttt{LOS}/\texttt{NLOS}/\texttt{Mobile}) regime sensing on multi-antenna arrays---for unseen hardware devices.

Despite rapid advances in Graph Representation Learning (GRL) \cite{kipf2017semi, hamilton2017inductive, brody2022attentive, chen2020simple, hu2020heterogeneous, bodnar2022neural}, directly applying existing GNNs or deep RFFI models to $\cG_t$ exposes three acute structural bottlenecks (Fig.~\ref{fig:scenario}, left):
\begin{enumerate}
    \item \emph{Subspace Entanglement and Static Position--Identity Shortcuts:} Because linear multipath channels alter waveform envelopes at $O(1)$ relative energy ($0~\mathrm{dB}$) whereas intrinsic circuit nonlinearities reside $25$--$40~\mathrm{dB}$ lower \cite{alshawabka2020exposing, restuccia2019deepradioid, cekic2021wireless}, stationary testbeds (such as ORBIT \cite{raychaudhuri2005orbit}) exhibit strong spurious correlation between static device coordinates $(x_u, y_u)$ and emitter identity. Entangled GNNs memorize path-loss and delay-spread profiles as identity shortcuts, collapsing to $18.1\%$ Macro-F1 across months and $44.5\%$ when routers move \cite{mazokha2025mobrffi, xie2025oob}. Conversely, unknown per-transmitter Equivalent Isotropically Radiated Power (EIRP) offsets leak hardware bias into spatial observables, degrading unseen-device regime classification.
    \item \emph{Homophily Breakdown, Oscillator Asynchrony, and Deep Over-Smoothing:} Foundational spatial and spectral GNNs (\texttt{GCN} \cite{kipf2017semi}, \texttt{GraphSAGE} \cite{hamilton2017inductive}, dynamic graph attention \texttt{GATv2} \cite{brody2022attentive}, \texttt{GIN} \cite{xu2019powerful}, \texttt{APPNP} \cite{gasteiger2019predict}, \texttt{GPR-GNN} \cite{chien2021adaptive}, initial-residual identity \texttt{GCNII} \cite{chen2020simple}, and Heterogeneous Graph Transformer \texttt{HGT} \cite{hu2020heterogeneous}) assume homophilic feature consistency across incident edges \cite{zhu2020beyond, rusch2023survey}. On wireless bipartite graphs, however, each AP possesses an independent RF front-end phase/gain frame and local oscillator offset, inducing a skew-symmetric bipartite $1$-cochain $f_{\mathrm{CFO},e} = f_{\mathrm{Tx},u} - f_{\mathrm{Rx},v}$ \cite{shen2024receiver, jiang2011statistical}. Worse, MAC-spoofing attacks attach genuine physical waveforms of an attacker to a legitimate MAC vertex, creating severe star-level heterophily that standard message passing smears across multi-hop neighbors while over-smoothing dense fleets of identical-chipset nodes (e.g., $66$ identical Atheros \texttt{AR5212} NICs) at depth.
    \item \emph{Over-Parameterization and Open-Set Blindness in Black-Box Neural Sheaves:} Cellular sheaf theory \cite{hansen2019toward, bodnar2022neural, barbero2022sheaf} generalizes graphs by equipping vertices and edges with vector stalks and linear restriction maps. Yet existing Neural Sheaf Diffusion architectures (\texttt{Diag-NSD}, \texttt{O(d)-NSD} \cite{bodnar2022neural}) parameterize transport maps via per-layer edge-conditioned black-box MLPs ($283\mathrm{K}$--$440\mathrm{K}$ parameters). Physically, however, non-Euclidean frame distortion across links on $\cG_t$ stems from each receiving AP's intrinsic RF front-end phase/gain reference frame and slow drift---a \emph{vertex-anchored} gauge field rather than arbitrary pairwise edge interactions. Predicting per-layer edge-MLP transport matrices is therefore physically misspecified and severely over-parameterized: it memorizes training-time AP constellations, degrades under $L=16$ deep diffusion, collapses on open-set unregistered emitters across multi-AP benchmarks ($43.6\%$--$56.2\%$ AUROC), and remains blind to $(d-C)$-dimensional orthogonal nullspace anomalies whenever $C/d < 0.08$ \cite{wang2022vim}.
\end{enumerate}

To resolve these challenges from first principles, we propose \textbf{PhySheaf} (and its coding-rate-repulsive variant \textbf{PhySheaf-MCR}), a white-box dual-stalk cellular sheaf paradigm uniting algorithm unfolding \cite{monga2021algorithm, chan2022redunet}, combinatorial cohomology \cite{hansen2019toward, jiang2011statistical}, and unbalanced optimal transport \cite{chizat2018scaling, sarlin2020superglue} (Fig.~\ref{fig:scenario}, right). Rather than treating authentication, spoofing defense, open-set rejection, and spatial sensing as competing black-box multi-task objectives, \texttt{PhySheaf} shows that algebraic orthogonal projection and cellular sheaf cohomology turn the classical antagonism between RF hardware fingerprints and multipath propagation into \emph{bidirectional ISAC synergy}: zero-parameter orthogonal subspaces sever static position--identity shortcuts at the physical layer, while vertex-anchored gauge trivialization and coboundary gating interlock the dual stalks in closed loop---security gates purify spatial localization from forged links, and unlabeled hardware affinity cancels unknown transmitter EIRP baselines in spatial sensing. Replacing edge-conditioned black-box MLPs, convolutions, and BatchNorm with this exact physical-topological structure yields four main contributions:
\begin{itemize}
    \item \textbf{Closed-Form Orthogonal Subspace Split \& Intrinsic $U(1)$ Phase Cancellation:} Without black-box adversarial training, iterative front-end solvers, or learned weights, we project each received IEEE~802.11 preamble onto the orthogonal complement $\cP_{\cC}^\perp$ of the finite-impulse-response (FIR) multipath subspace, algebraically annihilating the dominant $O(1)$ linear multipath identity shortcut while preserving propagation geometry in $\cP_{\cC}$. Pairing a precomputed one-shot linear channel pseudoinverse with phase-canceling spectral Wiener deconvolution over $\cC^\perp$-orthonormalized PA, quadrature I/Q, and clock-skew probe bases yields carrier-phase-invariant $168$-dimensional hardware stalks $\bxi_e^{\mathrm{hw}} \in \cP_{\cC}^\perp$ strictly orthogonal to spatial stalks $\bxi_e^{\mathrm{geo}}$ (Proposition~\ref{prop:dual_stalk}).
    \item \textbf{Vertex-Anchored Cohomological Trivialization \& Pre-Aggregation Coboundary Defense:} Anchoring sheaf transport to AP hardware reference frames instead of edge-conditioned MLPs, \texttt{PhySheaf} unifies an ambient-temperature-invariant bipartite $1$-cochain oscillator solver (Proposition~\ref{prop:cochain_inv}), one-shot per-AP $SO(2)^{d/2}$ Givens orthogonal gauge trivialization with Tikhonov AP-drift absorption, and a pre-aggregation prototype-prior tri-coboundary iteratively reweighted least-squares (IRLS) gate feeding a $7$-observable Neyman--Pearson detector. This cohomological core severs heterophilic MAC-spoofing contagion \emph{prior} to node pooling and spatial readout while overcoming deep over-smoothing up to $L=16$ layers (optionally sharpened by a $2$-scalar Woodbury maximal coding-rate repulsion step, \texttt{PhySheaf-MCR})---naturally delivering a zero-convolution, zero-BatchNorm architecture with only $25.0\mathrm{K}$--$42.1\mathrm{K}$ trainable parameters.
    \item \textbf{Bidirectional ISAC Spatial Sensing \& Nullspace-Identifiable Open-World Transduction:} Exploiting cross-stalk reciprocity for unseen-device sensing, \texttt{PhySheaf} shields a $\mathbf{z}_u$-decoupled $SE(2)$-equivariant forward-Friis maximum a posteriori (MAP) Gauss--Newton trilateration head against forged links via its security gate on $2$-D AP grids, and conversely leverages zero-label hardware-fingerprint affinity from $\cP_{\cC}^\perp$ to cancel unknown transmitter EIRP baselines in coherent-array regime sensing. For zero-gradient open-world graph inference, we establish non-vanishing sheaf Dirichlet energy alongside a theoretical lower bound on $(d-C)$-dimensional orthogonal-nullspace anomaly detectability in the low-rank $C < d$ classifier regime (Proposition~\ref{prop:dirichlet_ood}), coupling a rank-aware dual-space open-set bank with rogue-modulated KL-unbalanced Dustbin--Sinkhorn optimal transport ($0$ trainable parameters).
    \item \textbf{Native Bipartite Benchmarks, Pareto-Frontier Leap \& White-Box Circuit Inversion:} Moving beyond artificial single-receiver $k$-NN graphs, we establish a five-benchmark native wireless bipartite evaluation suite spanning four real-world testbeds (\texttt{MobRFFI-4to3AP}, \texttt{WiSig-Raw-5AP}, \texttt{WiSig-150Tx-18AP}, and \texttt{WiFi-Robust-Array}) plus a five-spacing circuit-grounded digital twin (\texttt{WiFi-Sim-Spacing}) against $10$ published GRL baselines and $2$ diagnostic controls over five seeds. Across scales, \texttt{PhySheaf} shifts the accuracy--efficiency Pareto frontier with $7.7\times$--$12.2\times$ fewer parameters than \texttt{O(d)-NSD} ($10.2\times$ mean), delivering $+5.9\%$ ($+6.3\%$ MCR) higher four-benchmark mean ID Macro-F1 (up to $+14.3\%$ vs.\ \texttt{O(d)-NSD} and $+12.3\%$ [$+13.2\%$ MCR] vs.\ the strongest published GRL baseline), $+19.6\%$ higher mean open-set AUROC ($+18.0\%$--$+38.4\%$ across multi-AP graphs), $0.67$--$5.13\,\mathrm{m}$ ($0.66$--$5.27\,\mathrm{m}$ MCR) localization RMSE reduction vs.\ \texttt{O(d)-NSD} (cutting AP-outage error $2.19$--$2.34\,\mathrm{m}$ below all published GRL baselines), and $+12.8\%$ ($+15.2\%$ MCR) regime F1 gain over \texttt{HGT} ($+16.3\%$/$+18.7\%$ vs.\ \texttt{O(d)-NSD}), while enabling high-fidelity white-box inversion of ground-truth SPICE RF circuit distortion parameters ($R^2 = 0.919$--$0.943$) at $\PhySheafCPULatMs\,\mathrm{ms}$ CPU ($\PhySheafGPULatMs\,\mathrm{ms}$ GPU) per $150$-node snapshot. The standalone open-source library will be publicly released upon acceptance.
\end{itemize}

\section{Related Work}
\label{sec:related}

\subsection{Cross-Domain RFFI and Physical-Layer Spoofing Defense}
Early deep-learning RFFI pipelines applied $1$-D/$2$-D CNNs directly to raw I/Q waveforms or time-frequency spectrograms \cite{restuccia2019deepradioid, soltani2020more}, suffering severe degradation across days, rooms, and receivers due to multipath channel entanglement \cite{alshawabka2020exposing, hanna2022wisig}. Subsequent studies introduced channel-independent spectrograms and length-versatile noise-robust backbones \cite{shen2023length}, spectral regrowth and CFO fusion \cite{xie2025oob}, cross-receiver mixing augmentation \cite{wan2025sigmix}, collaborative multi-receiver fusion \cite{shen2024receiver}, and white-box rate-reduction transformers \cite{yu2020mcr2, chan2022redunet, zhang2026rfcrate}. In parallel, physical-layer MAC-spoofing and Sybil defenses have exploited RSSI ratios \cite{sheng2008detecting}, channel impulse responses \cite{xiao2009channel}, or multi-antenna angle-of-arrival signatures \cite{xiong2013securearray}. Nevertheless, single-receiver RFFI ignores sparse multi-AP network topology, whereas classical spatial spoofing detectors cannot authenticate mobile emitters or survive AP hardware outages.

\subsection{Graph Representation Learning and Cellular Sheaf Diffusion}
GNNs have achieved notable success in wireless resource allocation and link scheduling \cite{eisen2020optimal, shen2021graph, he2021overview}. However, message-passing architectures such as \texttt{GCN} \cite{kipf2017semi}, \texttt{GraphSAGE} \cite{hamilton2017inductive}, \texttt{GATv2} \cite{brody2022attentive}, and \texttt{GIN} \cite{xu2019powerful} act as low-pass graph filters that suffer over-smoothing at depth \cite{rusch2023survey} and vulnerability to heterophilic edges \cite{zhu2020beyond}. Polynomial/residual spectral filters (\texttt{APPNP} \cite{gasteiger2019predict}, \texttt{GPR-GNN} \cite{chien2021adaptive}, \texttt{GCNII} \cite{chen2020simple}) and heterogeneous attention (\texttt{HGT} \cite{hu2020heterogeneous}) mitigate smoothing on citation networks, yet lack geometric mechanisms to calibrate asynchronous per-AP RF reference frames or reject forged MAC links before aggregation. Cellular sheaf Laplacians \cite{hansen2019toward} and Neural Sheaf Diffusion (\texttt{Diag-NSD}, \texttt{O(d)-NSD} \cite{bodnar2022neural, barbero2022sheaf}) equip edges with orthogonal transport maps, offering an elegant topological framework for heterophily. However, learning restriction maps via black-box edge-MLPs incurs $283\mathrm{K}$--$440\mathrm{K}$ parameters (growing linearly with depth $L$) and overfits training-time AP geometries.

\subsection{Open-Set Recognition and Unbalanced Optimal Transport}
Practical IoT networks operate in an open world where unregistered devices arrive continuously \cite{hanna2021openset}. Recent open-set RFFI methods such as \texttt{OpenRFI} \cite{yang2025openrfi} rely on test-time gradient fine-tuning, risking catastrophic drift under high rogue ratios. In general machine learning, energy-based scoring \cite{liu2020energy}, shrinkage Mahalanobis distance \cite{ledoit2004well}, and Virtual-logit Matching (\texttt{ViM}) \cite{wang2022vim} highlight the importance of the subspace orthogonal to closed-set classifier weights, while entropic Sinkhorn optimal transport (OT) \cite{cuturi2013sinkhorn}, unbalanced KL-divergence OT \cite{chizat2018scaling}, and dustbin-augmented graph matching \cite{sarlin2020superglue} enable structured assignment. Table~\ref{tab:conceptual} summarizes how \texttt{PhySheaf} unifies these threads into a lightweight, zero-convolution white-box sheaf architecture.

\begin{table*}[!t]
\centering
\caption{Conceptual and Structural Comparison Between \texttt{PhySheaf} and Existing RFFI / Graph Learning Paradigms}
\label{tab:conceptual}
\setlength{\tabcolsep}{4.2pt}
\renewcommand{\arraystretch}{1.14}
\resizebox{\textwidth}{!}{%
\begin{tabular}{lccccc}
\toprule
\textbf{Capability / Architectural Dimension} & \textbf{Single-RX RFFI} \cite{shen2023length, xie2025oob, wan2025sigmix} & \textbf{Sample $k$-NN Graph RFFI} & \textbf{Homophilic / Deep GNNs} \cite{kipf2017semi, brody2022attentive, chen2020simple, hu2020heterogeneous} & \textbf{Black-Box Neural Sheaf} \cite{bodnar2022neural, barbero2022sheaf} & \textbf{\texttt{PhySheaf} (Ours)} \\
\midrule
Graph Topology Origin & None (i.i.d.\ single link) & Artificial similarity $k$-NN & Native Device--AP bipartite & Native Device--AP bipartite & \textbf{Native Device--AP / Antenna bipartite} \\
Position--ID De-Shortcutting & Heuristic / Equalizer & Entangled channel + RF & Dual-branch MLP (no $\mathbf{P}_{\cC}^\perp$ proof) & Black-box stalk MLP & \textbf{Closed-form $0$-param $\mathbf{P}_{\cC}^\perp \perp \mathbf{P}_{\cC}$ QR--Wiener split} \\
Heterogeneous AP \& LO Calibration & Fixed single RX & Fails across SDR hardware & Shared frame ($\mathbf{z}_u \approx \mathbf{z}_v$) & $283\mathrm{K}$--$440\mathrm{K}$ edge-MLPs & \textbf{Per-AP $SO(2)^{d/2}$ Givens + $1$-cochain Gauss--Seidel ($1$ param)} \\
MAC-Spoofing Edge Defense & Post-hoc packet outlier & Corrupts $k$-NN neighbors & Post-hoc MLP after smoothing & Post-hoc coboundary MLP & \textbf{Pre-aggregation Tri-Coboundary IRLS gate + $7$-D NP head} \\
Deep Anti-Oversmoothing ($L \le 16$) & N/A & Collapses at $L \ge 4$ & Residual heuristic (\texttt{GCNII}) & Degrades at $L=16$ ($-5.6\%$) & \textbf{Tikhonov-damped $SO(2)^{d/2}$ + stalk anchor (+Woodbury MCR)} \\
Open-Set \& Whole-Graph Transduction & Closed-set / grad TTA \cite{yang2025openrfi} & Closed-set softmax & Fails under rank / AP shift & Multi-AP collapse ($43.6\%$--$56.2\%$) & \textbf{$0$-param Rank-Aware Dual-Space Bank + Unbalanced Sinkhorn OT} \\
Unseen-Device Spatial Sensing & None & None & Anchor barycenter / EIRP-biased & Anchor barycenter ($10.5\,\mathrm{m}$ RMSE) & \textbf{Spoof-shielded Forward-MAP GN Trilateration \& EIRP-cancelled head} \\
Interpretability \& Param Footprint & Conv1D/2D + BN ($>200\mathrm{K}$) & Conv + GNN ($>200\mathrm{K}$) & Black-box ($52\mathrm{K}$--$903\mathrm{K}$) & Black-box ($283\mathrm{K}$--$440\mathrm{K}$) & \textbf{White-box ($0$ Conv, $0$ BN, $25.0\mathrm{K}$--$42.1\mathrm{K}$, $10.2\times$ smaller)} \\
\bottomrule
\end{tabular}%
}
\end{table*}

\begin{figure*}[!t]
    \centering
    \includegraphics[width=0.92\textwidth]{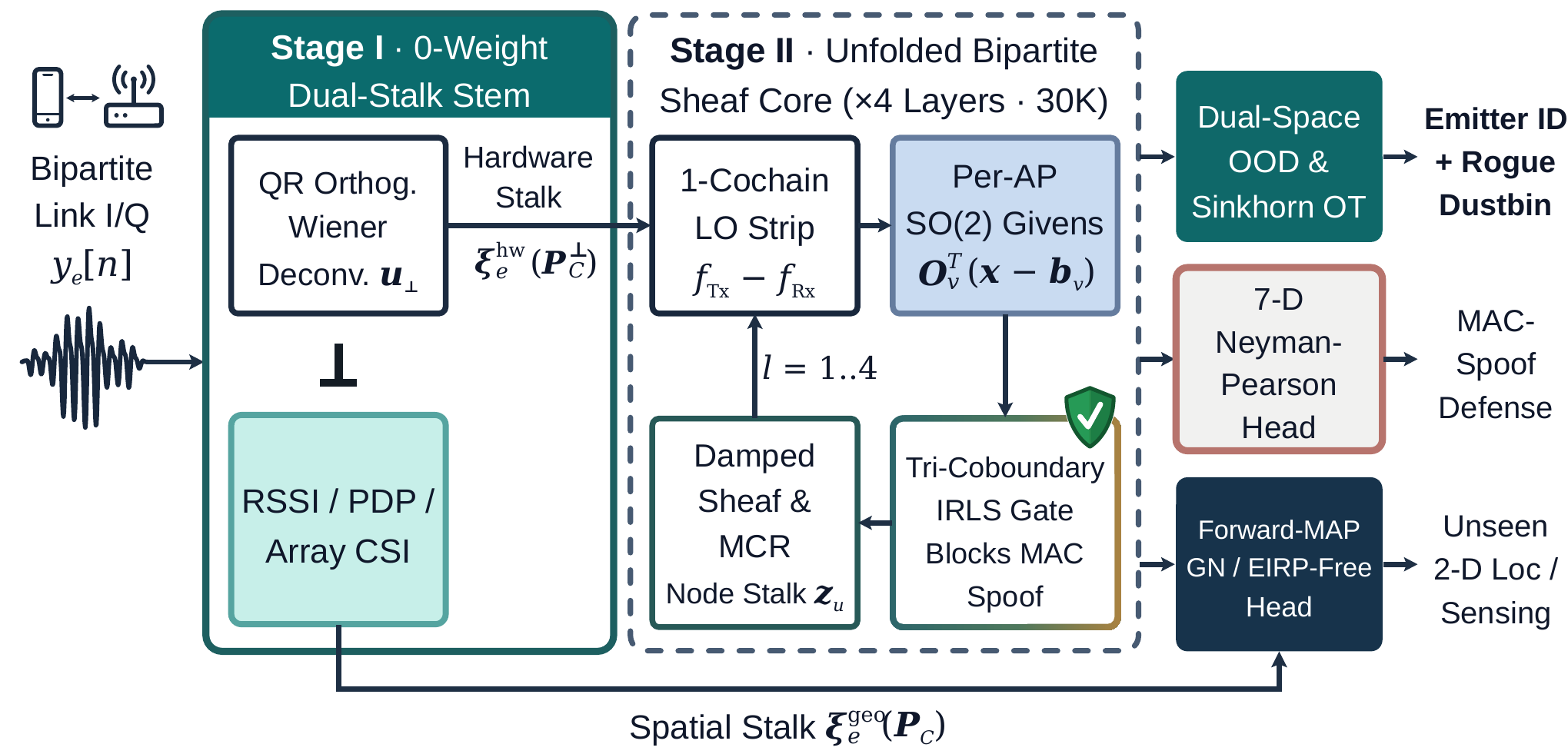}
    \caption{Three-stage white-box architecture of \texttt{PhySheaf} ($0$ Conv1D/2D, $0$ BatchNorm, $25.0\mathrm{K}$--$42.1\mathrm{K}$ trainable parameters; $30.2\mathrm{K}$ mean). Stage~I analytically decomposes each link preamble $y_e[n]$ into orthogonal hardware ($\bxi_e^{\mathrm{hw}} \in \cP_{\cC}^\perp$) and spatial ($\bxi_e^{\mathrm{geo}} \in \cP_{\cC}$) stalks in a single closed-form pass with zero learned weights. Stage~II unfolds a $3$-iteration bipartite $1$-cochain LO solver, affine-corrected per-AP $SO(2)^{d/2}$ Givens sheaf transport, a pre-aggregation tri-coboundary IRLS gate blocking MAC spoofing, and damped sheaf/MCR updates across $L=4$ layers. Stage~III performs $7$-D Neyman--Pearson spoof defense, spoof-shielded inductive spatial readout (receiving the decoupled $\bxi_e^{\mathrm{geo}}$ bypass), and zero-gradient open-world transduction via dual-space out-of-distribution (OOD) scoring and unbalanced Dustbin--Sinkhorn OT.}
    \label{fig:arch}
\end{figure*}

\section{Bipartite Wireless Graph Formulation and Zero-Parameter Dual-Stalk Stem}
\label{sec:stem}

\subsection{Dynamic Bipartite IoT Topology and Multi-Threat Model}
Consider a distributed wireless IoT infrastructure observed over discrete temporal snapshots $t \in \{1, 2, \dots\}$. Each snapshot forms a native physical bipartite graph $\cG_t = (\cV_{\mathrm{tx}}, \cV_{\mathrm{ap}}, \cE_t)$, where $\cV_{\mathrm{tx}} = \{1, \dots, N_t\}$ denotes active transmitter vertices (grouped by claimed MAC address within a short coherence window), $\cV_{\mathrm{ap}} = \{1, \dots, M_t\}$ denotes receiving APs (at known $2$-D coordinates $\mathbf{q}_v \in \mathbb{R}^2$) or coherent antenna elements, and $\cE_t \subseteq \cV_{\mathrm{tx}} \times \cV_{\mathrm{ap}}$ ($|\cE_t| = E_t$) denotes observed wireless links bounded by Cell-Free association degree $|\cE_t(u)| \le k$.

For each link $e = (u, v) \in \cE_t$ aggregating $K_e$ consecutive IEEE~802.11a/g/n legacy preambles (L-STF + L-LTF reference waveform $s_{\mathrm{ref}}[n] \in \mathbb{C}^L$ of unit root-mean-square (RMS) power), the $m$-th complex baseband observation at sample rate $f_s$ is governed by the nonlinear passband-to-baseband cascade:
\begin{equation}
\label{eq:rx_waveform}
\begin{aligned}
    y_{e,m}[n] &= e^{j(\phi_{0,e,m} + 2\pi f_{\mathrm{CFO},e} n / f_s)}(h_{e,m} * x_{\mathrm{tx}, \tilde{u}(e)})[n] \\
    &\quad + w_{e,m}[n],
\end{aligned}
\end{equation}
for $n = 0, \dots, L-1$, where $\tilde{u}(e)$ is the \emph{true physical silicon emitter} originating link $e$, $x_{\mathrm{tx},\tilde{u}}[n] = \mathcal{F}_{\mathrm{Tx},\tilde{u}}(s_{\mathrm{ref}})[n]$ encodes nonlinear PA memory and quadrature I/Q modulator impairments \cite{morgan2006generalized, valkama2001advanced}, $h_{e,m}[n]$ is the unknown finite-support multipath channel impulse response (including heterogeneous AP front-end filtering $\mathcal{F}_{\mathrm{Rx},v}$), $\phi_{0,e,m} \in [-\pi, \pi)$ is the random packet initial phase, $f_{\mathrm{CFO},e} = f_{\mathrm{Tx},\tilde{u}(e)} - f_{\mathrm{Rx},v} + \Delta f_{\mathrm{amb},t}$ is the net carrier frequency offset (CFO) combining transmitter/AP crystal offsets and ambient temperature drift $\Delta f_{\mathrm{amb},t}$ \cite{moose1994technique}, and $w_{e,m}[n] \sim \mathcal{CN}(0, \sigma_{w,e}^2)$ is circular complex white Gaussian noise.

We address four simultaneous adversarial and operational conditions on target-domain snapshots $\cG_t$ (see Fig.~\ref{fig:arch}):
\begin{enumerate}
    \item \emph{Closed-Set Drift \& AP Outage:} Legitimate registered emitters $\cV_{\mathrm{legit}} = \{u \in \cV_{\mathrm{tx}} : y_u \in \{0, \dots, C-1\}\}$ undergo cross-month oscillator/temperature drift and topological AP failures ($\cV_{\mathrm{ap}}^{\mathrm{tgt}} \subsetneq \cV_{\mathrm{ap}}^{\mathrm{src}}$).
    \item \emph{Open-Set Unregistered Rogues:} Newly arrived transmitters $\cV_{\mathrm{rogue}} = \{u \in \cV_{\mathrm{tx}} : y_u = -1\}$ never observed during source training transmit on $\cG_t$.
    \item \emph{MAC-Spoofing Heterophilic Edge Injection:} An adversary ($\tilde{u}(e) \neq u$) spoofs a legitimate node $u \in \cV_{\mathrm{legit}}$, injecting forged links $\cE_{\mathrm{spoof}} \subset \cE_t$ into node $u$'s bipartite star $\cE_t(u)$.
    \item \emph{Device-Disjoint Inductive Spatial Sensing:} Only $70\%$ of physical hardware devices ($\cV_{\mathrm{tx}}^{\mathrm{loc\text{-}train}}$) provide spatial supervision during source training; $2$-D coordinates $\mathbf{p}_u \in \mathbb{R}^2$ (or $3$-state propagation regimes $r_u \in \{\texttt{LOS}, \texttt{NLOS}, \texttt{Mobile}\}$) are evaluated strictly on the disjoint $30\%$ unseen devices ($\cV_{\mathrm{tx}}^{\mathrm{loc\text{-}eval}}$).
\end{enumerate}

\subsection{\texorpdfstring{Closed-Form Channel-Orthogonal Hardware Stalk ($\bxi_e^{\mathrm{hw}} \in \cP_{\cC}^\perp$)}{Closed-Form Channel-Orthogonal Hardware Stalk}}
To eliminate static position--identity shortcuts without adversarial training or iterative front-end solvers, Stage~I analytically maps each CFO-compensated unit-RMS preamble $\mathbf{z}_e \in \mathbb{C}^L$ onto the linear multipath complement \emph{in a single closed-form pass ($0$ learned weights)}. Throughout, writing $\bxi_e^{\mathrm{hw}} \in \cP_{\cC}^\perp$ and $\bxi_e^{\mathrm{geo}} \in \cP_{\cC}$ serves as shorthand denoting real feature stalks extracted strictly from waveform projections in $\cC^\perp = \mathrm{Range}(\mathbf{P}_{\cC}^\perp)$ and $\cC = \mathrm{Range}(\mathbf{P}_{\cC})$, respectively.

\subsubsection{Finite-Support Multipath Shift Basis and Single-Shot Pseudoinverse}
Practical packet synchronization admits causal multipath taps ($L_{\mathrm{post}}$) alongside pre-cursor filter leakage ($L_{\mathrm{pre}}$, total support $L_h = L_{\mathrm{pre}} + L_{\mathrm{post}}$; $L_h = 28, L_{\mathrm{pre}} = 6$ at $L=320$, and $L_h = 12, L_{\mathrm{pre}} = 0$ at $L \le 256$). Let $\mathbf{S}_{\mathrm{lin}} \in \mathbb{C}^{L \times L_h}$ denote the finite-support FIR multipath shift matrix generated by lag shifts $\{-L_{\mathrm{pre}}, \dots, L_{\mathrm{post}}-1\}$ of $\mathbf{s}_{\mathrm{ref}}$, and let $\mathbf{Q}_{\mathrm{ch}} \in \mathbb{C}^{L \times L_h}$ ($\mathbf{Q}_{\mathrm{ch}}^{\mathrm{H}}\mathbf{Q}_{\mathrm{ch}} = \mathbf{I}_{L_h}$) be its reduced QR orthonormal basis. Precomputing the orthogonal projectors onto the linear multipath subspace $\cC = \mathrm{Range}(\mathbf{S}_{\mathrm{lin}})$ and its complement $\cC^\perp$ alongside the regularized one-shot linear channel pseudoinverse yields
\begin{align}
    \mathbf{P}_{\cC} &= \mathbf{Q}_{\mathrm{ch}}\mathbf{Q}_{\mathrm{ch}}^{\mathrm{H}}, \qquad \mathbf{P}_{\cC}^\perp = \mathbf{I}_L - \mathbf{Q}_{\mathrm{ch}}\mathbf{Q}_{\mathrm{ch}}^{\mathrm{H}}, \label{eq:orth_proj}\\
    \mathbf{G}_{\mathrm{pinv}} &= \bigl(\mathbf{S}_{\mathrm{lin}}^{\mathrm{H}}\mathbf{S}_{\mathrm{lin}} + \mu_{\mathrm{ls}} L\,\mathbf{I}_{L_h}\bigr)^{-1}\mathbf{S}_{\mathrm{lin}}^{\mathrm{H}} \in \mathbb{C}^{L_h \times L}, \label{eq:g_pinv}
\end{align}
where $\mu_{\mathrm{ls}} \in \{0.008, 0.012\}$ stabilizes band-edge subcarriers. Both $\mathbf{Q}_{\mathrm{ch}}$ and $\mathbf{G}_{\mathrm{pinv}}$ depend solely on the standard reference $\mathbf{s}_{\mathrm{ref}}$ and are cached once offline ($0$ learned weights).

\subsubsection{Phase-Canceling Closed-Form Orthogonal Wiener Deconvolution}
Direct orthogonal projection $\mathbf{r}_{\perp,e} = \mathbf{P}_{\cC}^\perp \mathbf{z}_e$ annihilates the dominant $O(1)$ linear multipath component $\mathbf{S}_{\mathrm{lin}}\mathbf{h}_e$, yet leaves transmitter circuit distortions filtered by $h_e[n]$ and rotated by the unknown packet/AP carrier phase $e^{j\phi_{0,e}}$. Rather than running iterative alternating deconvolution or constructing post-hoc phase quotient invariants, we pair the one-shot linear channel estimate $\hat{\mathbf{h}}_{e,\mathrm{ls}} = \mathbf{G}_{\mathrm{pinv}}\mathbf{z}_e$ with $\mathbf{r}_{\perp,e}$ in the $N_{\mathrm{fft}}$-point Fourier domain ($\widehat{\mathbf{H}}_{e,\mathrm{ls}} = \mathcal{F}_{N_{\mathrm{fft}}}(\hat{\mathbf{h}}_{e,\mathrm{ls}})$ and $\widehat{\mathbf{R}}_{\perp,e} = \mathcal{F}_{N_{\mathrm{fft}}}(\mathrm{pad}_{L_{\mathrm{pre}}}(\mathbf{r}_{\perp,e}))$) and project the Wiener-deconvolved residual back onto $\cC^\perp$:
\begin{align}
    \mathbf{u}_{\mathrm{eq},e} &= \mathcal{F}_{N_{\mathrm{fft}}}^{-1}\!\left(\frac{\widehat{\mathbf{H}}_{e,\mathrm{ls}}^* \odot \widehat{\mathbf{R}}_{\perp,e}}{|\widehat{\mathbf{H}}_{e,\mathrm{ls}}|^2 + \gamma_{e,\mathrm{eq}}}\right)_{\!0:L-1}, \label{eq:wiener_deconv}\\
    \mathbf{u}_{\perp,e} &= \mathbf{P}_{\cC}^\perp \mathbf{u}_{\mathrm{eq},e} \in \cC^\perp, \label{eq:u_perp}
\end{align}
where the band-averaged regularizer $\gamma_{e,\mathrm{eq}} = \frac{0.018}{N_{\mathrm{fft}}}\|\widehat{\mathbf{H}}_{e,\mathrm{ls}}\|_2^2 > 0$ prevents division by zero or noise amplification across deep spectral nulls. Cross-multiplying $\widehat{\mathbf{H}}_{e,\mathrm{ls}}^*$ against $\widehat{\mathbf{R}}_{\perp,e}$ simultaneously equalizes multipath dispersion on the hardware residual and cancels any global $U(1)$ phase factor $e^{j\phi_{0,e}}$ directly at the waveform level, while the outer $\mathbf{P}_{\cC}^\perp$ projection enforces strict zero leakage back into $\cC$.

\subsubsection{Orthonormal \texorpdfstring{$\cC^\perp$}{C-perp} Spectral-Envelope Hardware Readout}
To resolve distinct silicon impairments within $\cC^\perp$, we pre-orthonormalize three physical probe bases strictly inside $\cC^\perp$ via two-pass modified Gram--Schmidt against $\mathbf{Q}_{\mathrm{ch}}$ ($\mathbf{Q}_{\mathrm{ch}}^{\mathrm{H}}[\mathbf{U}_{\mathrm{pa}}, \mathbf{U}_{\mathrm{iq}}, \mathbf{U}_{\mathrm{clk}}] = \mathbf{0}$): (i) an \emph{envelope-stratified PA gain/phase basis} $\mathbf{U}_{\mathrm{pa}} \in \mathbb{C}^{L \times 16}$ spanning Gaussian amplitude shells $s_{\mathrm{ref}}[n]\exp(-(|\tilde{s}_{\mathrm{ref}}[n]| - c_m)^2 / 2\sigma_a^2)$ and lagged odd-order memory terms $s_{\mathrm{ref}}[n-m]|s_{\mathrm{ref}}[n-m]|^{2p}$ \cite{saleh1981frequency, morgan2006generalized}; (ii) a \emph{widely-linear quadrature I/Q image basis} $\mathbf{U}_{\mathrm{iq}} \in \mathbb{C}^{L \times 8}$ spanning delayed conjugate mirror modes $s_{\mathrm{ref}}^*[n-m]$, $s_{\mathrm{ref}}^*[n]|s_{\mathrm{ref}}[n]|^2$, and conjugate finite differences \cite{valkama2001advanced}; and (iii) a \emph{clock-skew and phase-ringing basis} $\mathbf{U}_{\mathrm{clk}} \in \mathbb{C}^{L \times 12}$ spanning time-warped derivatives $(n - L/2)^p \Delta s_{\mathrm{ref}}[n]$ (capturing sampling frequency offset, SFO) and instantaneous-frequency ringing modes $s_{\mathrm{ref}}[n](\Delta \angle s_{\mathrm{ref}}[n])^p$. Evaluating $\mathbf{c}_{\mathrm{blk},e} = L^{-1/2}\mathbf{U}_{\mathrm{blk}}^{\mathrm{H}}\mathbf{u}_{\perp,e}$ ($\mathrm{blk} \in \{\mathrm{pa}, \mathrm{iq}, \mathrm{clk}\}$) and concatenating $[\Re(\mathbf{c}_{\mathrm{blk},e}), \Im(\mathbf{c}_{\mathrm{blk},e}), |\mathbf{c}_{\mathrm{blk},e}|]$ ($108$-D), a $12$-subband image-rejection cross-spectrum of $\mathbf{u}_{\perp,e}$ against $\mathcal{F}_{64}(\mathbf{s}_{\mathrm{ref}}^*)$ ($12$-D), $8$-segment pooled moments of $\mathbf{u}_{\perp,e}\odot \mathbf{s}_{\mathrm{ref}}^*$ and $|\mathrm{LPF}(\mathbf{u}_{\perp,e}\odot \mathbf{s}_{\mathrm{ref}})|$ ($32$-D), and $16$-bin symmetric adjacent-channel spectral regrowth computed strictly on $\mathbf{u}_{\perp,e}$ ($16$-D) yields a unified $168$-dimensional hardware vector across all sequence lengths $L$:
\begin{equation}
\label{eq:hw_stalk_readout}
    \bxi_{e,m}^{\mathrm{hw}} = \bigl[\mathbf{f}_{\mathrm{pa},e,m};\, \mathbf{f}_{\mathrm{iq},e,m};\, \mathbf{f}_{\mathrm{clk},e,m};\, \mathbf{f}_{\mathrm{env},e,m};\, \mathbf{f}_{\mathrm{acpr},e,m}\bigr] \in \mathbb{R}^{168},
\end{equation}
along with the L-STF noise-normalized orthogonal excess $\epsilon_e^{\mathrm{ex}} = \log(1 + \max(0, \|\mathbf{r}_{\perp,e}\|_2^2/L - \hat{\sigma}_{\mathrm{STF},e}^2)/(\hat{\sigma}_{\mathrm{STF},e}^2 + \varepsilon_0))$. Across $K_e$ frames on link $e$, vectors are aggregated via unit-sphere extrinsic directional pooling $\bar{\mathbf{h}}_e = \overline{\|\mathbf{h}\|}\cdot (\sum_m \bxi_{e,m}^{\mathrm{hw}}) / \|\sum_m \bxi_{e,m}^{\mathrm{hw}}\|_2$ and standardized solely using source-domain variance-floored statistics.

\begin{proposition}[Closed-Form Multipath Annihilation \& Intrinsic $U(1)$ Phase Invariance]
\label{prop:dual_stalk}
For any finite-support FIR multipath channel $\mathbf{h}_e \in \mathbb{C}^{L_h}$ with support $(L_{\mathrm{pre}}, L_{\mathrm{post}})$, any purely linear channel output $\mathbf{z}_e^{\mathrm{lin}} = \mathbf{S}_{\mathrm{lin}}\mathbf{h}_e$ satisfies $\mathbf{r}_{\perp,e}(\mathbf{z}_e^{\mathrm{lin}}) = \mathbf{0}$ and $\mathbf{u}_{\perp,e}(\mathbf{z}_e^{\mathrm{lin}}) = \mathbf{0}$ identically, yielding zero linear-channel response across all $\cC^\perp$ probe bases. Moreover, for any nonzero observation $\mathbf{z}_e \in \mathbb{C}^L$ and any global carrier or AP front-end phase rotation $\mathbf{z}_e \mapsto e^{j\phi_0}\mathbf{z}_e$ ($\phi_0 \in [-\pi, \pi)$), the closed-form deconvolved waveform satisfies $\mathbf{u}_{\perp,e}(e^{j\phi_0}\mathbf{z}_e) \equiv \mathbf{u}_{\perp,e}(\mathbf{z}_e)$ and $\bxi_{e,m}^{\mathrm{hw}}(e^{j\phi_0}\mathbf{z}_e) \equiv \bxi_{e,m}^{\mathrm{hw}}(\mathbf{z}_e)$ identically without quotient maps, while remaining strictly orthogonal to $\cC$ ($\langle \mathbf{u}_{\perp,e}(\mathbf{z}_e), \mathbf{z}_{\mathrm{ch}}\rangle = 0,\; \forall \mathbf{z}_{\mathrm{ch}} \in \cC$).
\end{proposition}
\begin{IEEEproof}
By reduced QR factorization, $\mathrm{Range}(\mathbf{Q}_{\mathrm{ch}}) = \mathrm{Range}(\mathbf{S}_{\mathrm{lin}}) = \cC$, so $\mathbf{r}_{\perp,e}(\mathbf{S}_{\mathrm{lin}}\mathbf{h}_e) = (\mathbf{I}_L - \mathbf{Q}_{\mathrm{ch}}\mathbf{Q}_{\mathrm{ch}}^{\mathrm{H}})\mathbf{Q}_{\mathrm{ch}}\mathbf{R}_{\mathrm{ch}}\mathbf{h}_e = \mathbf{0}$, whence $\widehat{\mathbf{R}}_{\perp,e} = \mathbf{0}$ and $\mathbf{u}_{\perp,e}(\mathbf{S}_{\mathrm{lin}}\mathbf{h}_e) = \mathbf{0}$ in Eqs.~\eqref{eq:wiener_deconv}--\eqref{eq:u_perp}. Under $\mathbf{z}_e \mapsto e^{j\phi_0}\mathbf{z}_e$, RMS normalization preserves unit norm while complex linearity of $\mathbf{G}_{\mathrm{pinv}}$, $\mathbf{P}_{\cC}^\perp$, zero-padding, and $\mathcal{F}_{N_{\mathrm{fft}}}$ maps $\widehat{\mathbf{H}}_{e,\mathrm{ls}} \mapsto e^{j\phi_0}\widehat{\mathbf{H}}_{e,\mathrm{ls}}$ and $\widehat{\mathbf{R}}_{\perp,e} \mapsto e^{j\phi_0}\widehat{\mathbf{R}}_{\perp,e}$. Consequently, $|\widehat{\mathbf{H}}_{e,\mathrm{ls}}|^2$ and $\gamma_{e,\mathrm{eq}}$ remain unchanged, while $(e^{-j\phi_0}\widehat{\mathbf{H}}_{e,\mathrm{ls}}^*) \odot (e^{+j\phi_0}\widehat{\mathbf{R}}_{\perp,e}) = \widehat{\mathbf{H}}_{e,\mathrm{ls}}^* \odot \widehat{\mathbf{R}}_{\perp,e}$ cancels $e^{j\phi_0}$ identically at every FFT bin, leaving $\mathbf{u}_{\perp,e}$ and Eq.~\eqref{eq:hw_stalk_readout} strictly invariant. Finally, Hermiticity and idempotence of $\mathbf{P}_{\cC}^\perp$ ensure $\langle \mathbf{P}_{\cC}^\perp \mathbf{u}_{\mathrm{eq},e}, \mathbf{P}_{\cC}\mathbf{v}\rangle = \langle \mathbf{u}_{\mathrm{eq},e}, \mathbf{P}_{\cC}^\perp \mathbf{P}_{\cC}\mathbf{v}\rangle = 0$ for all $\mathbf{P}_{\cC}\mathbf{v} \in \cC$.
\end{IEEEproof}

\subsection{\texorpdfstring{Channel-Subspace Spatial Stalk ($\bxi_e^{\mathrm{geo}} \in \mathbb{R}^{24}$)}{Channel-Subspace Spatial Stalk}}
Complementing $\bxi_e^{\mathrm{hw}} \in \cP_{\cC}^\perp$, the spatial stalk $\bxi_e^{\mathrm{geo}} \in \mathbb{R}^{24}$ retains channel-subspace propagation geometry in two deployment-matched forms:
\begin{itemize}
    \item \emph{Multi-AP Grid Stalk:} Concatenates true-power RSSI (dBm), L-LTF SNR $\gamma_e$, the $16$-tap peak-aligned normalized power delay profile (PDP) from $\hat{\mathbf{h}}_e$, RMS delay spread $\sigma_{\tau,e}$, peak-tap dominance, and normalized AP Cartesian/polar anchor coordinates $[\tilde{\mathbf{q}}_v, \|\tilde{\mathbf{q}}_v-\mathbf{c}\|_2, \angle(\tilde{\mathbf{q}}_v-\mathbf{c})/\pi]$, paired with reliability weight $w_e^{\mathrm{prior}} = 1 + 0.15\tanh(\log \tilde{\gamma}_e)$.
    \item \emph{Coherent Multi-Antenna Array Stalk:} Over a coherent $W$-packet burst ($1.28~\mathrm{s}$ at $W=128$) across $M_t=4$ antennas, deconvolving the two L-LTF symbols by the IEEE~802.11a active subcarrier sequence $\mathbf{L}_{52} \in \{\pm 1\}^{52}$ ($\hat{H}_{w,a}[k] = Y_{\mathrm{LTF},w,a}[k]/L_{52}[k]$) extracts timing-jitter-invariant observables: L-LTF SNR mean/std, $12$-tap CIR PDP, Rician $K$-factor, $\sigma_\tau$, multipath tail fraction, $2$nd-order unwrapped phase dispersion $\mathrm{std}_k(\Delta_k^2 \angle \hat{H})$, frequency/temporal directional coherence drops, multi-lag magnitude Doppler decorrelation ($1 - \langle |\hat{\mathbf{H}}_{w}|, |\hat{\mathbf{H}}_{w-\Delta}|\rangle$ at $\Delta \in \{16, 48\}$), inter-antenna standing-wave SNR contrast, and $4\times 4$ spatial covariance eigenvalue ratios ($\lambda_1/\mathrm{tr}(\mathbf{R}), \lambda_2/\lambda_1$).
\end{itemize}

\section{\texorpdfstring{\texttt{PhySheaf}: White-Box Cellular Sheaf Network}{PhySheaf: White-Box Cellular Sheaf Network}}
\label{sec:method}

Building upon $\cG_t$ equipped with $(\bxi_e^{\mathrm{hw}}, \bxi_e^{\mathrm{geo}}, f_{\mathrm{CFO},e}, w_e^{\mathrm{prior}})$, Stage~II and Stage~III of \texttt{PhySheaf} (Fig.~\ref{fig:arch}) solve a unified, hierarchical gauge-invariant minimum-coboundary energy problem over the bipartite wireless cellular sheaf. Specifically, the solver first strips scalar frequency gauge offsets on the bipartite $1$-cochain (\mbox{Section~IV-A}), then executes vertex-anchored $SO(2)^{d/2}$ orthogonal reference-frame trivialization and robust tri-coboundary diffusion over the vector stalks to sever forged heterophilic links prior to aggregation (\mbox{Section~IV-B}), and finally performs bidirectional cross-stalk spatial sensing (\mbox{Section~IV-C}) alongside zero-gradient whole-graph unbalanced measure transport on the purified dual subspaces (\mbox{Section~IV-D}). Prior to stalk lifting, snapshot-level common-mode bias is centered via $\tilde{\bxi}_e^{\mathrm{hw}} = \bxi_e^{\mathrm{hw}} - \alpha_{\mathrm{cm}}\bar{\bxi}^{\mathrm{hw}}$, with learnable scalar $\alpha_{\mathrm{cm}} = 0.4\sigma(\beta_{\mathrm{cm}})$.

\subsection{Unfolded Bipartite 1-Cochain Oscillator Calibration}
On a multi-AP graph, raw link CFO $f_{\mathrm{CFO},e}$ (in $\mathrm{kHz}$) entangles intrinsic emitter crystal offset $f_{\mathrm{Tx},u}$ with AP LO offset $-f_{\mathrm{Rx},v}$ and room-wide ambient temperature drift $\Delta f_{\mathrm{amb},t}$. To eliminate any uniform ambient drift \emph{prior} to Tikhonov-damped updates on arbitrary irregular weighted graphs, we first apply global edge-median gauge centering $\bar{f}_{\mathrm{CFO},e} = f_{\mathrm{CFO},e} - \mathrm{med}_{e' \in \cE_t}(f_{\mathrm{CFO},e'})$. Viewing $\bar{\mathbf{f}}_{\mathrm{CFO}} \in C^1(\cG_t; \mathbb{R})$ as a noisy bipartite $1$-cochain of the coboundary operator $(d_0 \mathbf{f})_e = f_{\mathrm{Tx},u(e)} - f_{\mathrm{Rx},v(e)}$ \cite{jiang2011statistical}, we minimize the damped weighted least-squares energy:
\begin{equation}
\label{eq:cochain_obj}
    \min_{\mathbf{f}_{\mathrm{Tx}},\,\mathbf{f}_{\mathrm{Rx}}} \sum_{e=(u,v) \in \cE_t}\! \omega_e \bigl(\bar{f}_{\mathrm{CFO},e} - f_{\mathrm{Tx},u} + f_{\mathrm{Rx},v}\bigr)^2 + \lambda_{\mathrm{rx}}\|\mathbf{f}_{\mathrm{Rx}}\|_2^2,
\end{equation}
where $\lambda_{\mathrm{rx}} = \mathrm{softplus}(\beta_{\mathrm{rx}}) + 0.8$ is a \emph{single} learnable damping parameter, with $\omega_e = 1$ on the initial pass (and $\omega_e = \omega_e^{(L-1)}$ upon penultimate refinement). Because $(f_{\mathrm{Tx},u}+c) - (f_{\mathrm{Rx},v}+c)$ has a $1$-D constant gauge nullspace on connected components, we unroll $K_{\mathrm{osc}} = 3$ alternating Gauss--Seidel Graph Poisson updates initialized from $f_{\mathrm{Tx},u}^{(0)} = (\sum_{e \in \cE_t(u)} \omega_e \bar{f}_{\mathrm{CFO},e}) / (\sum_{e \in \cE_t(u)} \omega_e)$ with median gauge fixing at each iteration $t = 1, 2, 3$:
\begin{align}
    \tilde{f}_{\mathrm{Tx},u}^{(t-1)} &= f_{\mathrm{Tx},u}^{(t-1)} - \mathrm{med}_{u'}\bigl(f_{\mathrm{Tx},u'}^{(t-1)}\bigr), \label{eq:osc_med}\\
    f_{\mathrm{Rx},v}^{(t)} &= \frac{\sum_{e \in \cE_t(v)} \omega_e \bigl(\tilde{f}_{\mathrm{Tx},u(e)}^{(t-1)} - \bar{f}_{\mathrm{CFO},e}\bigr)}{\sum_{e \in \cE_t(v)} \omega_e + \lambda_{\mathrm{rx}}}, \label{eq:osc_rx}\\
    f_{\mathrm{Tx},u}^{(t)} &= \frac{\sum_{e \in \cE_t(u)} \omega_e \bigl(\bar{f}_{\mathrm{CFO},e} + f_{\mathrm{Rx},v(e)}^{(t)}\bigr)}{\sum_{e \in \cE_t(u)} \omega_e}. \label{eq:osc_tx}
\end{align}
After $3$ iterations, letting $\hat{f}_{\mathrm{CFO},e} = \tilde{f}_{\mathrm{Tx},u(e)}^{(3)} - f_{\mathrm{Rx},v(e)}^{(3)}$, global residual median $\hat{\Delta} = \mathrm{med}_e(\bar{f}_{\mathrm{CFO},e} - \hat{f}_{\mathrm{CFO},e})$, and floored $0.35$-quantile residual scale $Q_{0.35,\mathrm{err}} = \max(0.35\,\mathrm{kHz}, Q_{0.35}(|\bar{\mathbf{f}}_{\mathrm{CFO}} - \hat{\mathbf{f}}_{\mathrm{CFO}} - \hat{\Delta}|))$, we obtain the normalized $1$-cochain coboundary residual $\delta_e^{\mathrm{osc}}$ and $4$-D bounded oscillator stalk $\mathbf{r}_e^{\mathrm{osc}} \in \mathbb{R}^4$:
\begin{align}
    \delta_e^{\mathrm{osc}} &= \min\!\Bigl(8.0,\, \frac{|\bar{f}_{\mathrm{CFO},e} - \hat{f}_{\mathrm{CFO},e} - \hat{\Delta}|}{3\,Q_{0.35,\mathrm{err}}}\Bigr), \label{eq:osc_res}\\
    \mathbf{r}_e^{\mathrm{osc}} &= \gamma_{\mathrm{osc}}\bigl[0.65\,\tilde{c}_e,\, \tanh(\tilde{c}_e),\, 0.65\,\tilde{f}_e,\, \tanh(\tilde{f}_e)\bigr]^\top, \label{eq:osc_stalk}
\end{align}
where $c_e^{\mathrm{deb}} = (\bar{f}_{\mathrm{CFO},e} + f_{\mathrm{Rx},v(e)}^{(3)}) - \mathrm{med}_{e'}(\bar{f}_{\mathrm{CFO},e'} + f_{\mathrm{Rx},v(e')}^{(3)})$, $\hat{f}_{\mathrm{Tx},u}$ is its $\omega_e$-weighted node average, $\tilde{c}_e, \tilde{f}_e$ are $S_{\mathrm{cfo}}$-normalized and clipped to $[-4, 4]$ with $S_{\mathrm{cfo}} = \max(6.0\,\mathrm{kHz}, Q_{0.75}(|\mathbf{c}^{\mathrm{deb}}|))$, and $\gamma_{\mathrm{osc}} = \sigma(0.8(S_{\mathrm{cfo}}/Q_{0.35,\mathrm{err}} - 7.5)) \in (0,1)$ automatically gates off CFO features if a dataset is pre-derotated.

\begin{proposition}[Ambient Temperature Drift Invariance]
\label{prop:cochain_inv}
On any arbitrary (possibly irregular) weighted bipartite graph $\cG_t$ with positive link weights $\{\omega_e > 0\}$ and damping $\lambda_{\mathrm{rx}} > 0$, under any uniform ambient frequency shift $f_{\mathrm{CFO},e}' = f_{\mathrm{CFO},e} + \Delta f_{\mathrm{amb}}$ across all links $e \in \cE_t$ ($\Delta f_{\mathrm{amb}} \in \mathbb{R}$), the median-precentered unfolded solver~\eqref{eq:osc_med}--\eqref{eq:osc_stalk} satisfies $\delta_e^{\mathrm{osc}}(\mathbf{f}_{\mathrm{CFO}}') = \delta_e^{\mathrm{osc}}(\mathbf{f}_{\mathrm{CFO}})$, $\mathbf{r}_e^{\mathrm{osc}}(\mathbf{f}_{\mathrm{CFO}}') = \mathbf{r}_e^{\mathrm{osc}}(\mathbf{f}_{\mathrm{CFO}})$, and $\hat{f}_{\mathrm{Tx},u}(\mathbf{f}_{\mathrm{CFO}}') = \hat{f}_{\mathrm{Tx},u}(\mathbf{f}_{\mathrm{CFO}})$ identically, whereas a single forged MAC-spoofing edge $e^\star=(u,v)$ with $\tilde{u}(e^\star) \neq u$ induces a non-zero coboundary jump proportional to $|f_{\mathrm{Tx},\tilde{u}(e^\star)} - f_{\mathrm{Tx},u}|$.
\end{proposition}
\begin{IEEEproof}
By shift equivariance of the sample median, $\mathrm{med}_{e'}(f_{\mathrm{CFO},e'} + \Delta f_{\mathrm{amb}}) = \mathrm{med}_{e'}(f_{\mathrm{CFO},e'}) + \Delta f_{\mathrm{amb}}$, whence the precentered input satisfies $\bar{f}_{\mathrm{CFO},e}' \equiv \bar{f}_{\mathrm{CFO},e}$ identically on every edge $e \in \cE_t$ regardless of unequal weighted AP degrees $W_v = \sum_{e \in \cE_t(v)}\omega_e$. Because every subsequent damped Gauss--Seidel step~\eqref{eq:osc_med}--\eqref{eq:osc_tx} and readout~\eqref{eq:osc_res}--\eqref{eq:osc_stalk} depends on $\mathbf{f}_{\mathrm{CFO}}$ solely through $\bar{\mathbf{f}}_{\mathrm{CFO}}$, all solver outputs are strictly invariant to $\Delta f_{\mathrm{amb}}$ (avoiding AP-degree-dependent Tikhonov bias $\frac{W_v}{W_v+\lambda_{\mathrm{rx}}}\Delta f_{\mathrm{amb}}$). Conversely, for a spoofed edge $e^\star=(u,v)$, $\bar{f}_{\mathrm{CFO},e^\star} + f_{\mathrm{Rx},v} \approx f_{\mathrm{Tx},\tilde{u}(e^\star)} - \bar{f}_0 \neq f_{\mathrm{Tx},u} - \bar{f}_0$, producing an irreducible star outlier in $\delta_{e^\star}^{\mathrm{osc}}$.
\end{IEEEproof}

\subsection{\texorpdfstring{Tikhonov-Damped $SO(2)^{d/2}$ Sheaf Diffusion and Tri-Coboundary IRLS Spoofing Gate}{Tikhonov-Damped SO(2) Sheaf Diffusion and Tri-Coboundary IRLS Spoofing Gate}}

\subsubsection{One-Shot Affine-Corrected Orthogonal Gauge Trivialization}
Each link's hardware-oscillator pair $[\tilde{\bxi}_e^{\mathrm{hw}}; \mathbf{r}_e^{\mathrm{osc}}] \in \mathbb{R}^{D_{\mathrm{hw}}+4}$ is lifted into an even-dimensional cellular sheaf stalk $\mathbb{R}^d$ ($d=128$) via a bias-free linear isometric map $\phi_{\mathrm{lift}}(\mathbf{u}) = \mathrm{GELU}(\mathrm{LN}(\mathbf{W}_{\mathrm{lift}}\mathbf{u}))$. Rather than predicting $O(d^2)$ transport matrices per edge per layer via black-box MLPs as in \texttt{O(d)-NSD} \cite{bodnar2022neural}, each AP $v \in \cV_{\mathrm{ap}}$ is parameterized by a static stalk bias $\mathbf{b}_v \in \mathbb{R}^d$ and $d/2$ Givens rotation angles $\bm{\vartheta}_v \in \mathbb{R}^{d/2}$ generating a block-diagonal orthogonal restriction map $\mathbf{O}_v = \bigoplus_{b=1}^{d/2} \mathbf{R}_2(\vartheta_{v,b}) \in SO(2)^{d/2} \subset O(d)$ ($O(d)$ cost, exact norm preservation $\|\mathbf{O}_v^\top \mathbf{x}\|_2 = \|\mathbf{x}\|_2$):
\begin{equation}
\label{eq:sheaf_lift}
    \tilde{\mathbf{x}}_e = \mathbf{O}_{v(e)}^\top \Bigl(\phi_{\mathrm{lift}}\bigl([\tilde{\bxi}_e^{\mathrm{hw}}; \mathbf{r}_e^{\mathrm{osc}}]\bigr) - \mathbf{b}_{v(e)}\Bigr) \in \mathbb{R}^d.
\end{equation}
Cohomologically, Eq.~\eqref{eq:sheaf_lift} performs a one-shot per-AP orthogonal gauge trivialization that transports every link observation into a common canonical transmitter stalk frame; all subsequent $L$ unfolded layers then execute scalar-weighted Tikhonov-damped diffusion directly in this trivialized frame without re-evaluating per-layer transport MLPs.

\subsubsection{Pre-Aggregation Prototype-Prior Tri-Coboundary IRLS Gate}
Let $\hat{\mathbf{W}}_{\mathrm{cls}} \in \mathbb{R}^{C \times d}$ denote row-normalized spherical class prototypes. Before layer $1$, we evaluate per-edge prototype concentration $p_e = \max(0, 0.5 - \max_c \langle \hat{\tilde{\mathbf{x}}}_e, \hat{\mathbf{w}}_c\rangle) + (1 - \langle \bm{\pi}_e, \bar{\bm{\pi}}_{u(e)}\rangle)$, where $\bm{\pi}_e = \mathrm{softmax}(12\,\hat{\mathbf{W}}_{\mathrm{cls}}\hat{\tilde{\mathbf{x}}}_e)$ and $\bar{\bm{\pi}}_u$ is the $w_e^{\mathrm{prior}}$-weighted star average, initializing clean node stalks $\mathbf{z}_u^{(0)}$ with trust weights $w_e^{(0)} = w_e^{\mathrm{prior}} / (1 + 1.4\delta_e^{\mathrm{osc}} + 0.35\delta_e^{\mathrm{geo}} + 1.1 p_e)$, where the spatial coboundary residual $\delta_e^{\mathrm{geo}}$ is initialized via a zero-gradient prior pass of the deployment spatial head (Section~\ref{sec:spatial_heads}) under uniform gate $\omega_e = 1$ (weighted by $w_e^{\mathrm{prior}}$), refreshed at $\ell = L-1$ under $\omega_e^{(L-1)}$, and evaluated under $g_e^{\mathrm{clean}}$ after layer $L$.

Across unfolded sheaf layers $\ell = 1, \dots, L$ ($L=4$ by default), let $\bpsi_v^{(\ell-1)} \in \mathbb{R}^d$ ($\bpsi_v^{(0)} = \mathbf{0}$) denote a dynamic cross-day AP drift cochain. Predicted edge stalks $\hat{\mathbf{x}}_e^{(\ell)} = \mathbf{z}_{u(e)}^{(\ell-1)} + \bpsi_{v(e)}^{(\ell-1)}$ yield hybrid Euclidean--angular hardware coboundary residuals and relative star jumps:
\begin{align}
    r_e^{\mathrm{hw},(\ell)} &= \frac{0.4}{d}\|\hat{\mathbf{x}}_e^{(\ell)} - \tilde{\mathbf{x}}_e\|_2^2 + 1.6\bigl(1 - \cos(\hat{\mathbf{x}}_e^{(\ell)}, \tilde{\mathbf{x}}_e)\bigr), \\
    \Delta r_e^{\mathrm{jump},(\ell)} &= \max\bigl(0,\, r_e^{\mathrm{hw},(\ell)} - 0.65\,\bar{r}_{u(e)}^{\mathrm{hw},(\ell)}\bigr),
\end{align}
where $\bar{r}_u^{\mathrm{hw},(\ell)}$ is the $\omega_e^{(\ell-1)}$-weighted star mean. Unrolling a non-convex Cauchy--Lorentz IRLS penalty $\rho_\tau(r) = \tau^2 \log(1 + r/\tau^2)$ over the \emph{tri-coboundary energy} couples all three physical stalks exclusively at the security gate:
\begin{align}
    \cE_e^{\mathrm{tri},(\ell)} &= r_e^{\mathrm{hw},(\ell)} + 1.5\Delta r_e^{\mathrm{jump},(\ell)} + w_{\mathrm{osc}}(\delta_e^{\mathrm{osc}})^2 \nonumber\\
    &\quad + w_{\mathrm{geo}}(\delta_e^{\mathrm{geo}})^2 + 0.35 w_{\mathrm{pri}} p_e, \label{eq:tri_energy}\\
    \omega_e^{(\ell)} &= \Bigl(1 + \frac{\cE_e^{\mathrm{tri},(\ell)}}{\tau_{\mathrm{IRLS}}^2}\Bigr)^{-1} \in (0, 1], \label{eq:irls_gate}
\end{align}
with positive learnable scalars $\tau_{\mathrm{IRLS}}, w_{\mathrm{osc}}, w_{\mathrm{geo}}, w_{\mathrm{pri}}$. Using spoof-attenuated weights $\tilde{w}_e^{(\ell)} = w_e^{\mathrm{prior}}\omega_e^{(\ell)}$, each layer updates the Tikhonov-damped AP drift cochain ($\lambda_{\mathrm{ap}} = \mathrm{softplus}(\beta_{\mathrm{ap}}) + 2.5$) and stalk-anchored emitter representation ($\eta_\ell = 0.75\sigma(\alpha_\ell)$):
\begin{align}
    \bpsi_v^{(\ell)} &= 0.35\,\bpsi_v^{(\ell-1)} + 0.65\,\frac{\sum_{e \in \cE_t(v)} \tilde{w}_e^{(\ell)}\bigl(\tilde{\mathbf{x}}_e - \mathbf{z}_{u(e)}^{(\ell-1)}\bigr)}{\sum_{e \in \cE_t(v)} \tilde{w}_e^{(\ell)} + \lambda_{\mathrm{ap}}}, \label{eq:ap_drift}\\
    \mathbf{z}_u^{(\ell)} &= (1 - \eta_\ell)\mathbf{z}_u^{(\ell-1)} + 0.15\eta_\ell\,\mathbf{z}_u^{(0)}\nonumber\\
    &\quad + 0.85\eta_\ell\,\frac{\sum_{e \in \cE_t(u)} \tilde{w}_e^{(\ell)}(\tilde{\mathbf{x}}_e - \bpsi_{v(e)}^{(\ell)})}{\sum_{e \in \cE_t(u)} \tilde{w}_e^{(\ell)}}. \label{eq:dev_update}
\end{align}
At penultimate layer $\ell = L-1$, the refined gates $\omega_e^{(L-1)}$ re-solve Eqs.~\eqref{eq:osc_med}--\eqref{eq:osc_stalk} and spatial residuals $\delta_e^{\mathrm{geo}}$, sharpening multi-stalk consensus. Notably, because $\mathbf{O}_v$, $\mathbf{b}_v$, and gate scalars are shared across layers, scaling depth from $L=4$ to $L=16$ adds \emph{only $12$ scalar step parameters} $\{\alpha_\ell\}$.

\subsubsection{\texorpdfstring{Woodbury Maximal Coding-Rate Repulsion (\texttt{PhySheaf-MCR})}{Woodbury Maximal Coding-Rate Repulsion (PhySheaf-MCR)}}
For dense same-chipset fleets or mobile arrays, we introduce an optional $2$-scalar repulsive coding-rate expansion step \cite{yu2020mcr2, chan2022redunet} applied to row-normalized node stalks $\hat{\mathbf{Z}}^{(\ell)} \in \mathbb{R}^{N_t \times d}$:
\begin{equation}
\label{eq:woodbury_mcr}
    \mathbf{Z}_{\mathrm{MCR}}^{(\ell)} = \mathrm{LN}\!\Bigl(\mathbf{Z}^{(\ell)} + \eta_r \sqrt{d}\,\bigl(\mathbf{I}_{N_t} + \tilde{\alpha}\hat{\mathbf{Z}}^{(\ell)}\hat{\mathbf{Z}}^{(\ell)\top}\bigr)^{-1}\hat{\mathbf{Z}}^{(\ell)}\Bigr),
\end{equation}
where $\tilde{\alpha} = (\mathrm{softplus}(\beta_{\mathrm{mcr}})+0.05)/N_t$ and Eq.~\eqref{eq:woodbury_mcr} exploits the exact Woodbury identity to reduce $O(d^3)$ inversion to $O(N_t^3)$ whenever $N_t < d$.

\subsubsection{7-Observable Neyman--Pearson Multi-Coboundary Detector}
After layer $L$, each link forms a $7$-D physical-topological discrepancy vector $\mathbf{c}_e = [e_e^{\mathrm{euc}}, e_e^{\mathrm{ang}}, \Delta r_e^{\mathrm{jump},(L)}, d_e^{\mathrm{cls}}, \delta_e^{\mathrm{osc}}, \delta_e^{\mathrm{geo}}, d_e^{\mathrm{ood}}]^\top \in \mathbb{R}^7$, uniting final Euclidean/angular sheaf coboundary errors, star-jump excess, edge-vs-node posterior disagreement $1 - \langle \bm{\pi}_e^{(L)}, \bm{\pi}_{u(e)}^{(L)}\rangle$, oscillator residual, spatial residual, and prototype out-of-distribution (OOD) margin. A calibrated linear log-likelihood-ratio head produces the MAC-spoofing probability $s_e^{\mathrm{spoof}} = \sigma(\mathbf{w}_{\mathrm{NP}}^\top \mathbf{c}_e + b_{\mathrm{NP}})$.

\subsection{Spoof-Shielded Deployment-Specific Inductive Spatial Heads}
\label{sec:spatial_heads}
To prevent forged MAC edges from dragging legitimate nodes toward an attacker's physical location, spatial readout operates strictly under a spoof-shielded precision gate $g_e^{\mathrm{clean}} = \max(10^{-4}, \omega_e^{(L)}(1 - 0.96\,s_e^{\mathrm{spoof}})^2)$ (for $2$-D trilateration; $\max(0.02, \omega_e^{(L)}(1 - 0.85\,s_e^{\mathrm{spoof}}))$ for array regime sensing), instantiating only the deployment-matched head (invoked with $\omega_e \in \{1, \omega_e^{(L-1)}\}$ in place of $g_e^{\mathrm{clean}}$ during Stage~II residual passes):

\subsubsection{Multi-AP 2-D Empirical-Bayes Forward-Friis MAP Trilateration Head}
Localization takes \emph{zero input from $\mathbf{z}_u^{(L)}$} and strips absolute AP coordinates from its $2$-layer link MLP ($40 \to 20 \to 2$ on $SE(2)$-invariant relative contrasts $[\bxi_{e,0:20}^{\mathrm{geo}},\, \bxi_{e,0:20}^{\mathrm{geo}} - \bar{\bxi}_{u(e),0:20}^{\mathrm{geo}}]$), whose two outputs $(\tilde{r}_{e,1}, \tilde{r}_{e,2})$ define per-link likelihood precision $\pi_e^{\mathrm{loc}} = \mathrm{softplus}(\tilde{r}_{e,1}+1) w_e^{\mathrm{prior}} g_e^{\mathrm{clean}}$ and bounded AP-barycenter log-affinity $2.4\tanh(\tilde{r}_{e,2}/2.4)$. Avoiding inverse-range attenuation and Jensen bias, we model forward observables $y_{e,c} \in \{\mathrm{RSSI}_e, \mathrm{SNR}_e, \sigma_{\tau,e}\}$ ($s_c \in \{-1,-1,+1\}$) directly as $\hat{y}_{e,c}(d) = b_c + g_{v(e),c} + s_c \alpha_c \log(d + d_0)$, fitting heteroscedastic variances $\sigma_c^2$ via Gaussian negative log-likelihood (NLL) on clean source training links ($70\%$ mask). At test time, median-anchored centering strips cross-month drift, and each active channel $c \in \mathcal{A}$ is self-gated by its source-calibrated $R_c^2 = \mathrm{clip}(1 - \sigma_c^2/\mathrm{Var}_{\mathrm{src}}(y_c), 0, 1)$. Evaluating the $\pi_e^{\mathrm{loc}}$-weighted Cauchy-robustified forward MAP energy $\sum_{e\in\cE_t(u)}\mathcal{J}_e^{\mathrm{fwd}}(\mathbf{p})$ over a $20 \times 20$ grid against a relaxed Gaussian prior $\mathcal{N}(\hat{\mathbf{p}}_u^{\mathrm{bary}}, \sigma_{\mathrm{pr}}^2(R^2)\mathbf{I}_2)$ centered at the $g_e^{\mathrm{clean}}$-weighted $SE(2)$-equivariant AP barycenter $\hat{\mathbf{p}}_u^{\mathrm{bary}}$ yields $\hat{\mathbf{p}}_u^{(0)}$, refined by $3$ damped Gauss--Newton steps ($k=1,2,3$):
\begin{equation}
\label{eq:gn_step}
\begin{aligned}
    \hat{\mathbf{p}}_u^{(k)} &= \hat{\mathbf{p}}_u^{(k-1)} - \frac{\rho_{\mathrm{gn}}}{\sum_{e \in \cE_t(u)} H_e^{\mathrm{fwd}} + \sigma_{\mathrm{pr}}^{-2}} \\
    &\quad \times \!\Bigl(\!\sum_{e \in \cE_t(u)}\!\! \nabla\mathcal{J}_e^{\mathrm{fwd}}(\hat{\mathbf{p}}_u^{(k-1)}) + \sigma_{\mathrm{pr}}^{-2}(\hat{\mathbf{p}}_u^{(k-1)} - \hat{\mathbf{p}}_u^{\mathrm{bary}})\!\Bigr),
\end{aligned}
\end{equation}
where both $\mathcal{J}_e^{\mathrm{fwd}}$ and its isotropic Huber curvature $H_e^{\mathrm{fwd}}$ are weighted by $\pi_e^{\mathrm{loc}} \propto w_e^{\mathrm{prior}} g_e^{\mathrm{clean}}$. High $R_c^2$ widens $\sigma_{\mathrm{pr}}(R^2)$ to localize even \emph{outside} a $3$-AP outage hull, while noisy RSSI falls back to topology and delay-spread likelihoods, producing standardized forward residual $\delta_e^{\mathrm{geo}} = \min\bigl(6.0, (|\mathcal{A}|^{-1}\sum_{c \in \mathcal{A}}((y_{e,c} - \hat{y}_{e,c}(\hat{d}_e))/\sigma_c)^2)^{1/2}\bigr)$ at $\hat{d}_e = \|\hat{\mathbf{p}}_{u(e)}^{(3)} - \mathbf{q}_{v(e)}\|_2$.

\subsubsection{Multi-Antenna Hardware-Affinity EIRP-Cancelled Regime Head}
On a 4-antenna gateway classifying unseen routers into $\{\texttt{LOS}, \texttt{NLOS}, \texttt{Mobile}\}$, let $\bar{\mathbf{g}}_u = (\sum_{e \in \cE_t(u)} w_e^{\mathrm{prior}} g_e^{\mathrm{clean}} \bxi_e^{\mathrm{geo}}) / (\sum_{e \in \cE_t(u)} w_e^{\mathrm{prior}} g_e^{\mathrm{clean}}) \in \mathbb{R}^{24}$ denote the spoof-shielded node-pooled spatial stalk, which directly yields the array-mode intra-star spatial coboundary residual $\delta_e^{\mathrm{geo}} = \frac{1}{\sqrt{24}}\|\bxi_e^{\mathrm{geo}} - \bar{\mathbf{g}}_{u(e)}\|_2$. Because unknown per-router TX power (EIRP) shifts SNR and Rician-$K$ baselines across devices, we exploit ISAC synergy to compute a \emph{zero-label} hardware-fingerprint cosine affinity matrix across coexisting burst nodes on $\cG_t$:
\begin{align}
    \tilde{A}_{uu'} &= e^{18(\langle \hat{\mathbf{z}}_u^{(L)}, \hat{\mathbf{z}}_{u'}^{(L)}\rangle - 0.80)}\,\mathbb{I}\bigl[\langle \hat{\mathbf{z}}_u^{(L)}, \hat{\mathbf{z}}_{u'}^{(L)}\rangle > 0.72\bigr], \nonumber\\
    A_{uu'}^{\mathrm{hw}} &= \frac{\tilde{A}_{uu'} + \mathbb{I}[u=u']}{\sum_{m=1}^{N_t} (\tilde{A}_{um} + \mathbb{I}[u=m])}, \label{eq:eirp_cancel}
\end{align}
grouping bursts from the \emph{same physical unseen router} across locations to subtract its device-specific EIRP baseline: $\tilde{\mathbf{g}}_u^{\mathrm{EIRP},\perp} = \bar{\mathbf{g}}_u - \sum_{u'} A_{uu'}^{\mathrm{hw}}\bar{\mathbf{g}}_{u'}$. Concatenating $10$ power-sensitive channels of $\tilde{\mathbf{g}}_u^{\mathrm{EIRP},\perp}$, $7$ snapshot interquartile range (IQR) context channels of $\bar{\mathbf{g}}_u$, and $4$ Doppler/covariance channels of $\bar{\mathbf{g}}_u$ forms the $21$-D vector feeding a compact $2$-layer classifier ($21 \to 32 \to 3$).

\begin{algorithm}[!t]
\caption{Zero-Gradient Open-World Target Inference in \texttt{PhySheaf}}
\label{alg:inference}
\begin{algorithmic}[1]
\REQUIRE Target snapshot $\cG_t = (\cV_{\mathrm{tx}}, \cV_{\mathrm{ap}}, \cE_t)$, frozen \texttt{PhySheaf} weights, source-calibrated dual-space open-set bank.
\ENSURE Node class predictions $\{\hat{y}_u\}$, rogue scores $\{s_u^{\mathrm{rogue}}\}$, edge spoof probabilities $\{s_e^{\mathrm{spoof}}\}$, spatial estimates $\{\hat{\mathbf{p}}_u \text{ or } \hat{r}_u\}$.
\STATE Extract orthogonal stalks $(\bxi_e^{\mathrm{hw}}, \bxi_e^{\mathrm{geo}}, w_e^{\mathrm{prior}}, \epsilon_e^{\mathrm{ex}})$ via Eqs.~\eqref{eq:orth_proj}--\eqref{eq:hw_stalk_readout}.
\STATE Unfold $3$-step bipartite $1$-cochain Gauss--Seidel solver~\eqref{eq:osc_med}--\eqref{eq:osc_stalk} $\to (\mathbf{r}_e^{\mathrm{osc}}, \delta_e^{\mathrm{osc}}, \hat{f}_{\mathrm{Tx},u})$.
\STATE Lift stalks via $SO(2)^{d/2}$ Givens maps~\eqref{eq:sheaf_lift}; run $L$ damped sheaf layers~\eqref{eq:tri_energy}--\eqref{eq:dev_update} (refining $\delta_e^{\mathrm{osc}}, \delta_e^{\mathrm{geo}}$ at $\ell=L-1$) $\to (\mathbf{z}_u^{(L)}, \omega_e^{(L)})$.
\STATE Compute $7$-D NP spoof scores $s_e^{\mathrm{spoof}}$ and clean spatial gates $g_e^{\mathrm{clean}}$; evaluate inductive spatial head~\eqref{eq:gn_step} or~\eqref{eq:eirp_cancel}.
\STATE Pool spoof-shielded pre-MLP physical stalks $\bar{\bxi}_u^{\mathrm{phys}}$ and evaluate rank-aware open-set score $s_u^{\mathrm{rogue}}$ via Eq.~\eqref{eq:dual_ood}.
\STATE Compute inlier marginal masses $m_u^{\mathrm{in}} = \mathrm{clip}(\sigma(-(z(s_u^{\mathrm{rogue}})-0.85)/0.70), 0.06, 0.99)$ and run $12$ unbalanced Dustbin--Sinkhorn iterations~\eqref{eq:sinkhorn} from $\mathbf{P}^{(0)} = \exp(\mathbf{L}_{\mathrm{raw}}/\tau_{\mathrm{OT}})$ $\to \hat{y}_u = \arg\max_c L_{u,c}^{\mathrm{OT}}$.
\end{algorithmic}
\end{algorithm}

\subsection{Self-Supervised Training and Open-World Transduction}

\subsubsection{Zero-Rogue Link-Swap Training \& Orphan-Safe AP-Dropout}
Source training uses \emph{zero exposure to open-set rogues}. On each clean source snapshot, $25\%$ cross-emitter heterophilic spoof links are synthesized self-supervisedly by duplicating edges from donor node $u_1$ onto victim node $u_2$ ($y_{u_1} \neq y_{u_2}$), while active APs are randomly dropped ($p_{\mathrm{drop}} = 0.32$ when $M_t \ge 5$) subject to an orphan-safety guard preserving degree $\ge 1$ for every device. All trainable parameters are optimized jointly under $\mathcal{L} = \mathcal{L}_{\mathrm{CE}}^{\mathrm{ID}} + 0.55\,\mathcal{L}_{\mathrm{BCE}}^{\mathrm{spoof}} + 0.40\,\mathcal{L}_{\mathrm{spatial}}$.

\subsubsection{Subspace-Rank-Aware Dual-Space Open-Set Bank \& Unbalanced Dustbin--Sinkhorn OT}
Closed-set cosine logits $\mathbf{L}_{\mathrm{raw}} = s_{\mathrm{cls}}\hat{\mathbf{Z}}^{(L)}\hat{\mathbf{W}}_{\mathrm{cls}}^\top$ span at most a $\min(C, d)$-dimensional subspace of $\mathbb{R}^d$. After source training, we fit class prototypes in \emph{both} post-sheaf space ($\hat{\bm{\mu}}_c^{\mathrm{emb}} \in \mathbb{S}^{d-1}$, global mean $\bar{\mathbf{z}}_{\mathrm{src}}$) and spoof-shielded pre-MLP orthogonal hardware stalk space ($\hat{\bm{\mu}}_c^{\mathrm{phys}} \in \mathbb{S}^{D_{\mathrm{hw}}-1}$), plus Ledoit--Wolf shrinkage precision $\bLambda_{\mathrm{LW}} = (0.86\hat{\bm{\Sigma}} + 0.14\frac{\mathrm{tr}(\hat{\bm{\Sigma}})}{d}\mathbf{I}_d)^\dagger$ \cite{ledoit2004well}, source distance mean/std statistics, and median crystal offsets $\{\bar{f}_c^{\mathrm{cfo}}\}$ with mean intra-class interquartile scale $\sigma_{\mathrm{cfo}} = \max(1.2\,\mathrm{kHz}, \overline{\mathrm{IQR}}_c(f_{\mathrm{Tx}}))$. At test time ($0$ gradient updates, Algorithm~\ref{alg:inference}), let $z(\cdot)$ denote snapshot median/median absolute deviation (MAD) standardization, $d_{\mathrm{phys},u} = 1 - \max_c \langle \hat{\bar{\bxi}}_u^{\mathrm{phys}}, \hat{\bm{\mu}}_c^{\mathrm{phys}}\rangle$, and Helmholtz free energy $E_{\mathrm{Helm},u} = -\log\sum_c \exp(L_{\mathrm{raw},u,c}/\tau_E)$ \cite{liu2020energy} ($\tau_E = 6.0$ for $C \le 10$; $5.5$ for $C \ge 11$). For $C \le 10$, median-inlier mean alignment $\tilde{\mathbf{z}}_u = \mathrm{norm}(\hat{\mathbf{z}}_u^{(L)} - 0.55(\bar{\mathbf{z}}_{\mathrm{tgt,in}} - \bar{\mathbf{z}}_{\mathrm{src}}))$ yields $d_{\mathrm{Mahal},u} = \min_c \sqrt{(\tilde{\mathbf{z}}_u - \hat{\bm{\mu}}_c^{\mathrm{emb}})^\top \bLambda_{\mathrm{LW}}(\tilde{\mathbf{z}}_u - \hat{\bm{\mu}}_c^{\mathrm{emb}})}$ and $d_{\mathrm{cos},u} = 1 - \max_c \langle \tilde{\mathbf{z}}_u, \hat{\bm{\mu}}_c^{\mathrm{emb}}\rangle$, standardized by source mean/std as $\tilde{d}_{\mathrm{Mahal},u}$ and $\tilde{d}_{\mathrm{cos},u}$; for $C \ge 11$, $d_{\mathrm{cos},u} = 1 - \max_c \langle \hat{\mathbf{z}}_u^{(L)}, \hat{\mathbf{w}}_c\rangle$, $s_u^{\mathrm{cs}} = 0.82 z(d_{\mathrm{cos},u}) + 0.18 z(E_{\mathrm{Helm},u})$, and $w_p = 0.16$ ($11 \le C \le 40$) or $0.10$ ($C > 40$). The open-set rogue score adapts to subspace rank $C/d$:
\begin{equation}
\label{eq:dual_ood}
    s_u^{\mathrm{rogue}} \!=\! \begin{cases}
    0.50\tilde{d}_{\mathrm{Mahal},u} \!+\! 0.38\tilde{d}_{\mathrm{cos},u} \!+\! 0.12 z(d_{\mathrm{phys},u}) \\
    \;\; +\, 0.18 z(E_{\mathrm{Helm},u}) \!+\! \Delta_u^{\mathrm{aux}}, & \!\!\!\!\!C \le 10,\\[2pt]
    (1\!-\!w_p)s_u^{\mathrm{cs}} \!+\! w_p z(d_{\mathrm{phys},u}) \!+\! \Delta_u^{\mathrm{aux}}, & \!\!\!\!\!C \ge 11,
    \end{cases}
\end{equation}
where $\Delta_u^{\mathrm{aux}} = 0.12\gamma_{\mathrm{osc}} z(\min_{c \in \mathcal{N}_3(u)} |\hat{f}_{\mathrm{Tx},u}^{\mathrm{cal}} - \bar{f}_c^{\mathrm{cfo}}|/\sigma_{\mathrm{cfo}}) + 0.06 z(\bar{\epsilon}_u^{\mathrm{ex}})$ incorporates calibrated $1$-cochain crystal mismatch and waveform orthogonal excess, with $\mathcal{N}_3(u)$ denoting the top-$3$ candidate classes ranked by $0.75\langle \hat{\mathbf{z}}_u^{(L)}, \hat{\mathbf{w}}_c\rangle + 0.25\langle \hat{\bar{\bxi}}_u^{\mathrm{phys}}, \hat{\bm{\mu}}_c^{\mathrm{phys}}\rangle$ and $\hat{f}_{\mathrm{Tx},u}^{\mathrm{cal}} = \hat{f}_{\mathrm{Tx},u} - \mathrm{med}_{u' \in \mathcal{I}}(\hat{f}_{\mathrm{Tx},u'} - \bar{f}_{\hat{c}(u')}^{\mathrm{cfo}})$ removing median cross-day CFO shift over median-cosine inliers $\mathcal{I}$. Finally, to exploit multi-emitter coexistence across $\cV_{\mathrm{tx}}$ without allowing rogues to hijack registered classes, each node's row marginal mass is modulated by its inlier confidence $m_u^{\mathrm{in}} = \mathrm{clip}(\sigma(-(z(s_u^{\mathrm{rogue}})-0.85)/0.70), 0.06, 0.99)$ (routing $(1 - m_u^{\mathrm{in}})$ into an implicit rogue dustbin \cite{sarlin2020superglue}). Initializing the transport matrix from row-max-stabilized Gibbs kernel $\mathbf{P}^{(0)} = \exp((\mathbf{L}_{\mathrm{raw}} - \mathbf{l}_{\max}\mathbf{1}_C^\top)/\tau_{\mathrm{OT}})$ (with $l_{\max,u} = \max_c L_{\mathrm{raw},u,c}$ and $\tau_{\mathrm{OT}} = 2.2$), we execute $12$ KL-unbalanced Sinkhorn scaling iterations \cite{chizat2018scaling} ($\bar{m} = \frac{1}{C}\sum_u m_u^{\mathrm{in}}$, $\gamma_{\mathrm{col}} = 0.45$):
\begin{equation}
\label{eq:sinkhorn}
    \mathbf{P} \leftarrow \mathrm{diag}\!\Bigl(\frac{\mathbf{m}^{\mathrm{in}}}{\mathbf{P}\mathbf{1}_C}\Bigr)\mathbf{P}, \quad \mathbf{P} \leftarrow \mathbf{P}\,\mathrm{diag}\!\Bigl(\Bigl(\frac{\bar{m}\mathbf{1}_C}{\mathbf{P}^\top\mathbf{1}_{N_t}}\Bigr)^{\!\gamma_{\mathrm{col}}}\Bigr),
\end{equation}
producing refined whole-graph logits $\mathbf{L}^{\mathrm{OT}} = \mathbf{L}_{\mathrm{raw}} + \beta_{\mathrm{OT}}\log(\mathrm{row\_norm}(\mathbf{P}))$ with $\beta_{\mathrm{OT}} = 2.4$ and $\mathrm{row\_norm}(\mathbf{P})_{u,c} = P_{u,c} / \sum_{c'=0}^{C-1} P_{u,c'}$.

\begin{proposition}[Dirichlet Energy Lower Bound \& Low-Rank Nullspace Identifiability]
\label{prop:dirichlet_ood}
Define the normalized bipartite Dirichlet dispersion between $\ell_2$-normalized emitter stalks $\hat{\mathbf{z}}_u^{(L)}$ and AP cochain states $\hat{\bpsi}_v^{(L)}$ as $\cE_{\mathrm{Dir}}(\mathbf{Z}^{(L)}, \bpsi^{(L)}) = \frac{1}{|\cE_t|}\sum_{(u,v)\in\cE_t}\|\hat{\mathbf{z}}_u^{(L)} - \hat{\bpsi}_v^{(L)}\|_2^2$, and let $\cP_{\mathrm{ap}} = \{(u,u',v) : (u,v),(u',v)\in\cE_t,\; u \neq u'\}$ be the set of distinct emitter pairs sharing a common AP. Suppose initial stalks satisfy $\frac{1}{|\cP_{\mathrm{ap}}|}\sum_{(u,u',v)\in\cP_{\mathrm{ap}}}\|\hat{\mathbf{z}}_u^{(0)} - \hat{\mathbf{z}}_{u'}^{(0)}\|_2^2 \ge \delta_0 > 0$, with $\eta_\ell \in (0, 0.75]$ and $\lambda_{\mathrm{ap}} > 0$. Because Eq.~\eqref{eq:dev_update} anchors every layer to $0.15\eta_\ell \mathbf{z}_u^{(0)}$ while $\mathbf{O}_v \in SO(2)^{d/2}$ is isometric, any converged fixed point with non-degenerate emitter stalks preserves $\liminf_{L\to\infty}\cE_{\mathrm{Dir}}(\mathbf{Z}^{(L)}, \bpsi^{(L)}) > 0$, preventing directional collapse across co-AP emitters. Furthermore, when $C < d$, any open-set perturbation $\mathbf{z}_{\mathrm{rog}} = \hat{\bm{\mu}}_c^{\mathrm{emb}} + \mathbf{v}_\perp$ with $\mathbf{v}_\perp \in \mathrm{Span}(\mathbf{W}_{\mathrm{cls}})^\perp \setminus \{\mathbf{0}\}$ and $\langle \hat{\bm{\mu}}_c^{\mathrm{emb}}, \mathbf{v}_\perp\rangle = 0$ alters closed-set cosine logits purely via norm rescaling $(1+\|\mathbf{v}_\perp\|_2^2)^{-1/2}$, whereas the shrinkage Mahalanobis distance satisfies
\begin{equation}
\label{eq:mahal_lb}
\begin{aligned}
    &(\tilde{\mathbf{z}}_{\mathrm{rog}} - \hat{\bm{\mu}}_c^{\mathrm{emb}})^\top \bLambda_{\mathrm{LW}}(\tilde{\mathbf{z}}_{\mathrm{rog}} - \hat{\bm{\mu}}_c^{\mathrm{emb}}) \\
    &\quad \ge \frac{\|\mathbf{v}_\perp\|_2^2}{\bigl(0.86\lambda_{\max}(\hat{\bm{\Sigma}}) + 0.14\frac{\mathrm{tr}(\hat{\bm{\Sigma}})}{d}\bigr)(1+\|\mathbf{v}_\perp\|_2^2)} > 0,
\end{aligned}
\end{equation}
where $\tilde{\mathbf{z}}_{\mathrm{rog}} = \mathbf{z}_{\mathrm{rog}}/\|\mathbf{z}_{\mathrm{rog}}\|_2$.
\end{proposition}
\begin{IEEEproof}
By the Cauchy--Schwarz and triangle inequalities, for every co-AP pair $(u,u',v) \in \cP_{\mathrm{ap}}$, $\|\hat{\mathbf{z}}_u^{(L)} - \hat{\mathbf{z}}_{u'}^{(L)}\|_2^2 \le 2\|\hat{\mathbf{z}}_u^{(L)} - \hat{\bpsi}_v^{(L)}\|_2^2 + 2\|\hat{\mathbf{z}}_{u'}^{(L)} - \hat{\bpsi}_v^{(L)}\|_2^2$. Hence $\cE_{\mathrm{Dir}}(\mathbf{Z}^{(L)}, \bpsi^{(L)}) \to 0$ would force $\hat{\mathbf{z}}_u^{(L)} - \hat{\mathbf{z}}_{u'}^{(L)} \to \mathbf{0}$ for every pair $(u,u',v) \in \cP_{\mathrm{ap}}$, i.e., directional collapse of all distinct emitters sharing an AP onto the single vector $\hat{\bpsi}_v^{(L)}$. However, in Eq.~\eqref{eq:dev_update}, each emitter update is a strict convex combination of $\mathbf{z}_u^{(0)}$ (weight $0.15$) and its own star-averaged trivialized observation $\bar{\mathbf{m}}_u^{(\ell)} = \frac{\sum_{e\in\cE_t(u)}\tilde{w}_e^{(\ell)}(\tilde{\mathbf{x}}_e - \bpsi_{v(e)}^{(\ell)})}{\sum_{e\in\cE_t(u)}\tilde{w}_e^{(\ell)}}$ (weight $0.85$), where the damped AP drift cochain $\bpsi_v^{(\ell)}$ is bounded by $\lambda_{\mathrm{ap}} > 0$ and never equates $\tilde{\mathbf{x}}_{(u,v)}$ across distinct emitters $u \neq u'$. Taking the fixed-point difference $\mathbf{z}_u^\star - \mathbf{z}_{u'}^\star$ retains the non-vanishing initial component $0.15(\mathbf{z}_u^{(0)} - \mathbf{z}_{u'}^{(0)})$ together with distinct trivialized edge stalks (where, under non-degenerate edge observations or sufficiently large damping $\lambda_{\mathrm{ap}}$, residual drift differences across partially non-shared APs do not cancel $0.15(\mathbf{z}_u^{(0)} - \mathbf{z}_{u'}^{(0)})$), contradicting directional collapse and yielding $\liminf_{L\to\infty}\cE_{\mathrm{Dir}} > 0$.

For the second claim, $\mathbf{W}_{\mathrm{cls}}\mathbf{v}_\perp = \mathbf{0}$ implies $\mathbf{W}_{\mathrm{cls}}\tilde{\mathbf{z}}_{\mathrm{rog}} = (1+\|\mathbf{v}_\perp\|_2^2)^{-1/2}\mathbf{W}_{\mathrm{cls}}\hat{\bm{\mu}}_c^{\mathrm{emb}}$, leaving closed-set class rankings unchanged. Meanwhile, $\hat{\bm{\Sigma}}_{\mathrm{LW}} = 0.86\hat{\bm{\Sigma}} + 0.14\frac{\mathrm{tr}(\hat{\bm{\Sigma}})}{d}\mathbf{I}_d \preceq \bigl(0.86\lambda_{\max}(\hat{\bm{\Sigma}}) + 0.14\frac{\mathrm{tr}(\hat{\bm{\Sigma}})}{d}\bigr)\mathbf{I}_d$. By Loewner-order reversal of matrix inversion on positive-definite matrices, $\bLambda_{\mathrm{LW}} = \hat{\bm{\Sigma}}_{\mathrm{LW}}^{-1} \succeq \bigl(0.86\lambda_{\max}(\hat{\bm{\Sigma}}) + 0.14\frac{\mathrm{tr}(\hat{\bm{\Sigma}})}{d}\bigr)^{-1}\mathbf{I}_d$. Finally, since $\langle \hat{\bm{\mu}}_c^{\mathrm{emb}}, \mathbf{v}_\perp\rangle = 0$ and $\|\hat{\bm{\mu}}_c^{\mathrm{emb}}\|_2 = 1$, writing $s = \sqrt{1+\|\mathbf{v}_\perp\|_2^2} > 1$ yields $\|\tilde{\mathbf{z}}_{\mathrm{rog}} - \hat{\bm{\mu}}_c^{\mathrm{emb}}\|_2^2 = 2(1 - s^{-1}) = \frac{2\|\mathbf{v}_\perp\|_2^2}{s(1+s)} \ge \frac{\|\mathbf{v}_\perp\|_2^2}{s^2} = \frac{\|\mathbf{v}_\perp\|_2^2}{1+\|\mathbf{v}_\perp\|_2^2}$ (as $2s \ge 1+s$ for all $s \ge 1$), establishing Eq.~\eqref{eq:mahal_lb} across the $(d-C)$-dimensional classifier nullspace ($120$ of $128$ dimensions when $C=8$).
\end{IEEEproof}

\begin{table*}[!t]
\centering
\caption{Specifications of the Five Non-Overlapping Wireless Bipartite Graph Benchmarks}
\label{tab:benchmarks}
\setlength{\tabcolsep}{4.5pt}
\renewcommand{\arraystretch}{1.14}
\resizebox{\textwidth}{!}{%
\begin{tabular}{llcccccl}
\toprule
\textbf{Benchmark} & \textbf{Physical Testbed / Signal} & \textbf{Frames ($L, f_s$)} & \textbf{Legit / Rogue TX} & \textbf{AP / Ant Topology} & \textbf{Domain / Topology Shift} & \textbf{Spatial Task (70/30 Split)} \\
\midrule
\texttt{MobRFFI-4to3AP} \cite{mazokha2025mobrffi} & ORBIT Grid 802.11a/g ($54~\mathrm{dB}$ RSSI + CFO) & $29{,}800$ ($320, 20\,\mathrm{MS/s}$) & $11$ / $12$ & $4$ APs $\to$ $3$ APs ($k=3$) & Jul~19 $\to$ Aug~8 + \textbf{AP \texttt{20-1} outage} & Unseen-Dev $2$-D RMSE ($\mathrm{m}$) \\
\texttt{WiSig-Raw-5AP} \cite{hanna2022wisig} & ORBIT True-Power + Raw-CFO (ACK-filtered) & $15{,}685$ ($320, 20\,\mathrm{MS/s}$) & $32$ / $8$ & $5$ Corner/Center APs ($k=4$) & Multi-week Day~1 $\to$ Day~4 & Unseen-Dev $2$-D RMSE ($\mathrm{m}$) \\
\texttt{WiSig-150Tx-18AP} \cite{hanna2022wisig} & Large-Scale Cell-Free ($66$ same \texttt{AR5212}) & $1{,}020{,}643$ ($256, 25\,\mathrm{MS/s}$) & $120$ / $30$ & $18$ USRP N210/B210 ($k \in \{2..18\}$) & Multi-week Day~1 $\to$ Day~4 ($L \le 16$) & Unseen-Dev $2$-D RMSE ($\mathrm{m}$) \\
\texttt{WiFi-Robust-Array} \cite{xie2025oob} & Coherent $4$-Ant Array ($W=128$ bursts) & $76{,}288$ ($320, 20\,\mathrm{MS/s}$) & $8$ / $2$ & $4$-Element Coherent Array & Room \texttt{E1} $\to$ \texttt{E2} (\texttt{LOS}/\texttt{NLOS}/\texttt{Mob}) & Unseen-Dev 3-State Macro-F1 \\
\texttt{WiFi-Sim-Spacing} & Controlled $4$-Ant RF/SPICE Digital Twin & $381{,}440$ ($320, 20\,\mathrm{MS/s}$) & $8$ / $2$ & $d \in \{0.25, 0.50, 0.75, 1.0, 1.5\}\lambda$ & Room \texttt{E1} $\to$ \texttt{E2} + 6-Param SPICE GT & Regime F1 \& Circuit $R^2$ \\
\bottomrule
\end{tabular}%
}
\end{table*}

\section{Benchmark Suite and Experimental Protocol}
\label{sec:setup}

\subsection{Non-Overlapping Wireless Bipartite Benchmark Suite}
To evaluate all four tasks rigorously without artificial cosine-$k$-NN graphs, we curate five wireless bipartite graph benchmarks summarized in Table~\ref{tab:benchmarks}:
\begin{enumerate}
    \item \textbf{\texttt{MobRFFI-4to3AP}} \cite{mazokha2025mobrffi}: Extracted from $837$ raw ORBIT \texttt{.h5} epochs ($29{,}800$ frames, $L=320$ at $20\,\mathrm{MS/s}$) retaining calibrated true RSSI ($-66.5$ to $-12.3\,\mathrm{dBm}$), raw CFO, and meter coordinates on a $20\times 20\,\mathrm{m}$ grid. Models train on July~19 ($4$ corner APs: \texttt{1-1}, \texttt{1-20}, \texttt{19-19}, \texttt{20-1}; $11$ persistent shared legitimate transmitters) and evaluate zero-shot on August~8, where \emph{AP \texttt{20-1} suffered a real hardware outage} ($3$ active APs), $12$ newly arrived unregistered transmitters enter as open-set rogues, and $25\%$ MAC-spoofing links are injected from real rogue hardware. To test multi-burst node coexistence within each snapshot, every physical transmitter's capture window is partitioned into $2$ independent burst vertices ($22$ legitimate + $24$ rogue burst vertices per target snapshot). Each seed holds out $30\%$ of all $24$ cataloged physical devices (including one July~19-only source emitter) for inductive localization, evaluating strictly on held-out shared legitimate emitters ($16$ device-seed instances $\times 3$ snapshots $\times 2$ bursts $= 96$ evaluations spanning $9$ distinct unseen TXs across the five seeds).
    \item \textbf{\texttt{WiSig-Raw-5AP}} \cite{hanna2022wisig}: Built directly from unnormalized raw ORBIT captures across $5$ APs (\texttt{1-1}, \texttt{2-1}, \texttt{1-20}, \texttt{8-8}, \texttt{19-19}) and $40$ transmitters ($32$ legitimate, $8$ open-set rogues) from Day~1 to Day~4 ($15{,}685$ frames after L-SIG Viterbi decoding to strip short $14$-byte 802.11 ACK responses).
    \item \textbf{\texttt{WiSig-150Tx-18AP}} \cite{hanna2022wisig}: Large-scale Cell-Free IoT stress test comprising $1{,}020{,}643$ unequalized (\texttt{eq=0}) frames ($L=256$ at $25\,\mathrm{MS/s}$) across $150$ commercial off-the-shelf (COTS) Wi-Fi transmitters ($120$ legitimate, $30$ open-set rogues, including $66$ identical \texttt{AR5212} and $34$ \texttt{QCA986x} chipsets) and $18$ heterogeneous USRP N210/B210 APs across $4$ weeks ($k=4$ default; swept over $k \in \{2,3,4,6,18\}$ and $L \in \{1,\dots,16\}$).
    \item \textbf{\texttt{WiFi-Robust-Array}} \cite{xie2025oob}: Coherent $4$-antenna gateway dataset ($10$ COTS routers: $8$ legitimate, $2$ open-set rogues; $W=128$-packet bursts) transferring from room \texttt{E1} to unseen room \texttt{E2} across static \texttt{LOS} (\texttt{L1}/\texttt{L2}), obstructed \texttt{NLOS} (\texttt{L3}), and continuous \texttt{Mobile} (\texttt{M}) trajectories, directly testing immunity to position shortcuts and unseen-router $3$-state regime sensing.
    \item \textbf{\texttt{WiFi-Sim-Spacing}}: Controlled $4$-antenna behavioral RF/channel digital-twin extension ($381{,}440$ frames at $5.825\,\mathrm{GHz}$ following Saleh/Rapp PA and Valkama I/Q models \cite{saleh1981frequency, rapp1991effects, valkama2001advanced}) sweeping physical inter-element spacing $d \in \{0.25\lambda, 0.50\lambda, 0.75\lambda, 1.00\lambda, 1.50\lambda\}$ across \texttt{E1}$\to$\texttt{E2} with ground-truth circuit impairments (I/Q gain/phase imbalance, PA saturation/smoothness, AM/PM conversion, and SFO).
\end{enumerate}

\subsection{GRL Baselines, Diagnostic Controls, and Zero-Leakage Protocol}
We benchmark \texttt{PhySheaf} and \texttt{PhySheaf-MCR} against \textbf{$10$ published GRL baselines and $2$ diagnostic control baselines}: (i) non-graph diagnostic control \texttt{Single-Link Pool} (independent link-level pooling without multi-AP message passing); (ii) stalk-entangled diagnostic control \texttt{Entangled-GCN} (concatenating $[\bxi_e^{\mathrm{hw}}; \bxi_e^{\mathrm{geo}}]$ to quantify position--identity shortcut vulnerability); (iii) spatial/spectral GNNs \texttt{GCN} \cite{kipf2017semi}, \texttt{GraphSAGE} \cite{hamilton2017inductive}, dynamic graph attention \texttt{GATv2} \cite{brody2022attentive}, and \texttt{GIN} \cite{xu2019powerful}; (iv) deep anti-oversmoothing and heterophilic GNNs \texttt{APPNP} \cite{gasteiger2019predict}, \texttt{GPR-GNN} \cite{chien2021adaptive}, and initial-residual identity \texttt{GCNII} \cite{chen2020simple}; (v) heterogeneous graph transformer \texttt{HGT} \cite{hu2020heterogeneous}; and (vi) black-box neural sheaf diffusion \texttt{Diag-NSD} and \texttt{O(d)-NSD} \cite{bodnar2022neural}. For strict apples-to-apples fairness, \emph{every baseline receives the exact same zero-parameter dual-stalk inputs, identical $100\%$ clean source-node supervision, identical self-supervised link-swap spoofing and topological AP-dropout training ($68$ epochs, AdamW $\mathrm{lr}=3.5\times 10^{-3}$, hidden/stalk dimension $128$, $L=4$), identical $70\%/30\%$ device-disjoint spatial masks, and identical dual-space open-set calibration bank}. Every experiment is repeated across \textbf{five fixed random seeds ($0, 1, 2, 3, 4$)}, reporting mean $\pm$ std of Cross-Domain ID Macro-F1, Edge-Spoof AUROC, Open-Set Rogue AUROC, and Unseen-Device Localization RMSE ($\mathrm{m}$) or $3$-State Regime Macro-F1.

\subsection{Reproducibility and Open-Source Software Suite}
We have implemented \texttt{PhySheaf} and all $10$ published GRL baselines and $2$ diagnostic controls in a self-contained, zero-hardcoded-path PyTorch library (\texttt{PhySheaf-IoT}) requiring zero external graph-compilation dependencies. Unit tests programmatically verify zero Conv1D/2D or BatchNorm modules, $100\%$ gradient coverage across all trainable parameters, exact ambient CFO shift invariance (Proposition~\ref{prop:cochain_inv}), and standalone zero-data synthetic graph convergence. Upon acceptance of this manuscript, the complete source code, fixed-seed 5-run evaluation CLI, and parameterized dataset cache builders will be publicly released under an open-source MIT license.

\begin{figure*}[!t]
    \centering
    \includegraphics[width=0.90\textwidth]{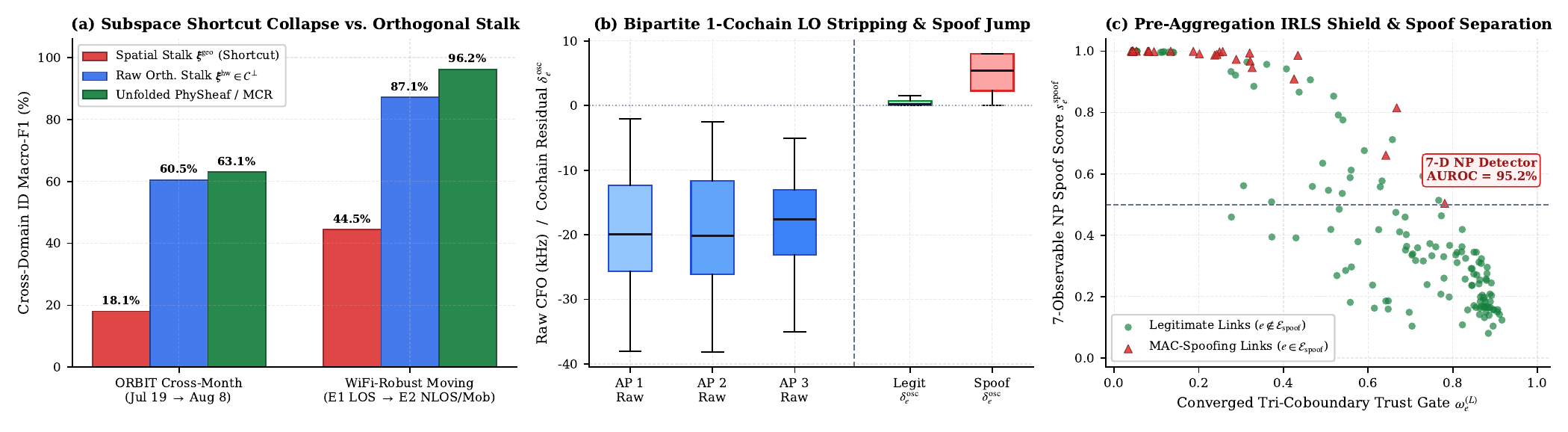}
    \caption{Empirical verification of \texttt{PhySheaf}'s white-box physical mechanisms. (a) Static position--identity shortcut audit: classifying emitters from the channel-subspace spatial stalk $\bxi^{\mathrm{geo}}$ collapses to $18.1\%$ across months and $44.5\%$ under mobility, whereas the channel-orthogonal stalk $\bxi^{\mathrm{hw}} \in \cP_{\cC}^\perp$ and unfolded \texttt{PhySheaf} generalize robustly. (b) On \texttt{MobRFFI-4to3AP}, the $3$-iteration bipartite $1$-cochain solver strips heterogeneous per-AP LO offsets while exposing sharp residual jumps $\delta_e^{\mathrm{osc}}$ on MAC-spoofing links. (c) Joint distribution of converged tri-coboundary IRLS gates $\omega_e^{(L)}$ and $7$-D Neyman--Pearson spoof scores $s_e^{\mathrm{spoof}}$ (representative target snapshot, $95.2\%$ AUROC; $5$-seed mean: $96.03\%$).}
    \label{fig:mechanisms}
\end{figure*}

\begin{table*}[!t]
\centering
\caption{Main 5-Seed End-to-End Comparison (Mean $\pm$ Std) Against 10 Published GRL Baselines and 2 Diagnostic Controls Across Four Real Wireless Bipartite Benchmarks}
\label{tab:main_arena}
\setlength{\tabcolsep}{3.6pt}
\renewcommand{\arraystretch}{1.01}
\resizebox{\textwidth}{!}{%
\begin{tabular}{l r cccc r cccc}
\toprule
& \multicolumn{5}{c}{\textbf{(a) \texttt{MobRFFI-4to3AP} (Jul~19 $4$~APs $\to$ Aug~8 $3$~APs Outage)}} & \multicolumn{5}{c}{\textbf{(b) \texttt{WiSig-Raw-5AP} (True-Power + Raw-CFO Cross-Month $5$~APs)}} \\
\cmidrule(lr){2-6} \cmidrule(lr){7-11}
\textbf{Model} & \textbf{Params} & \textbf{ID F1 (\%)} $\uparrow$ & \textbf{Spoof (\%)} $\uparrow$ & \textbf{Rogue (\%)} $\uparrow$ & \textbf{Loc RMSE (m)} $\downarrow$ & \textbf{Params} & \textbf{ID F1 (\%)} $\uparrow$ & \textbf{Spoof (\%)} $\uparrow$ & \textbf{Rogue (\%)} $\uparrow$ & \textbf{Loc RMSE (m)} $\downarrow$ \\
\midrule
\texttt{Single-Link Pool} (Ctrl.) & 80,261 & 50.68$\pm$5.08 & 91.77$\pm$1.51 & 39.40$\pm$11.21 & 9.042$\pm$0.858 & 82,949 & 58.53$\pm$8.31 & 92.83$\pm$1.39 & 42.85$\pm$6.20 & 5.203$\pm$0.236 \\
\texttt{Entangled-GCN} (Ctrl.) & 198,917 & 38.56$\pm$8.05 & 62.42$\pm$9.94 & 45.70$\pm$15.37 & 7.076$\pm$1.489 & 201,605 & \textbf{62.26$\pm$5.20} & 92.93$\pm$1.35 & 44.50$\pm$11.51 & \textbf{3.807$\pm$0.562} \\
\midrule
\texttt{GCN} \cite{kipf2017semi} & 195,845 & 37.27$\pm$7.85 & 61.82$\pm$6.36 & 40.67$\pm$10.30 & 8.064$\pm$1.024 & 198,533 & 58.71$\pm$6.68 & 93.10$\pm$0.59 & 47.96$\pm$11.72 & 3.980$\pm$0.650 \\
\texttt{GraphSAGE} \cite{hamilton2017inductive} & 310,533 & 47.91$\pm$2.25 & 81.79$\pm$3.50 & 47.60$\pm$7.66 & 11.436$\pm$2.453 & 313,221 & 61.61$\pm$5.12 & 94.20$\pm$1.36 & 48.16$\pm$3.41 & 5.006$\pm$0.896 \\
\texttt{GATv2} \cite{brody2022attentive} & 315,041 & 44.31$\pm$3.75 & 75.55$\pm$5.69 & 38.86$\pm$7.54 & 12.267$\pm$2.996 & 317,729 & 60.55$\pm$5.37 & 93.56$\pm$0.46 & 55.66$\pm$13.76 & 4.106$\pm$0.742 \\
\texttt{GIN} \cite{xu2019powerful} & 313,221 & 48.20$\pm$1.26 & 81.34$\pm$6.62 & 45.21$\pm$11.30 & 9.620$\pm$2.254 & 315,909 & 55.71$\pm$5.29 & 93.32$\pm$1.83 & 54.31$\pm$9.99 & 4.902$\pm$1.335 \\
\texttt{APPNP} \cite{gasteiger2019predict} & 80,261 & 42.23$\pm$3.56 & 74.37$\pm$2.11 & 25.87$\pm$6.46 & 7.525$\pm$0.910 & 82,949 & 57.47$\pm$3.01 & 86.50$\pm$0.90 & 35.86$\pm$5.28 & 3.942$\pm$0.602 \\
\texttt{GPR-GNN} \cite{chien2021adaptive} & 80,270 & 46.83$\pm$6.70 & 83.55$\pm$1.37 & 32.33$\pm$8.56 & 8.187$\pm$1.291 & 82,958 & 57.21$\pm$4.50 & 90.99$\pm$1.06 & 42.66$\pm$7.61 & 4.075$\pm$0.626 \\
\texttt{GCNII} \cite{chen2020simple} & 195,845 & 35.51$\pm$2.64 & 75.54$\pm$5.80 & 46.14$\pm$9.12 & 7.663$\pm$1.117 & 198,533 & 56.65$\pm$5.06 & 89.28$\pm$1.52 & 49.16$\pm$4.70 & 4.047$\pm$0.702 \\
\texttt{HGT} \cite{hu2020heterogeneous} & 889,349 & 49.83$\pm$5.29 & 86.25$\pm$2.25 & 47.33$\pm$4.13 & 9.179$\pm$1.590 & 892,037 & 56.59$\pm$5.89 & 95.23$\pm$1.06 & 47.21$\pm$9.93 & 4.099$\pm$0.899 \\
\texttt{Diag-NSD} \cite{bodnar2022neural} & 426,117 & 49.91$\pm$3.64 & 92.06$\pm$1.46 & 51.82$\pm$8.13 & 10.649$\pm$2.000 & 428,805 & 61.46$\pm$5.99 & 95.36$\pm$0.78 & 44.89$\pm$4.36 & 5.408$\pm$0.580 \\
\texttt{O(d)-NSD} \cite{bodnar2022neural} & 310,981 & 49.34$\pm$4.84 & 90.23$\pm$1.74 & 50.35$\pm$6.42 & 10.459$\pm$2.189 & 313,669 & 62.24$\pm$6.71 & \textbf{96.01$\pm$0.93} & 43.60$\pm$8.06 & 5.510$\pm$0.886 \\
\midrule
\textbf{\texttt{PhySheaf} (Ours)} & \textbf{25,400} & 61.72$\pm$2.92 & 96.03$\pm$0.58 & \textbf{88.77$\pm$4.45} & 5.331$\pm$2.325 & \textbf{28,284} & 59.99$\pm$5.95 & 89.17$\pm$1.06 & \textbf{66.41$\pm$10.54} & 4.841$\pm$1.910 \\
\textbf{\texttt{PhySheaf-MCR} (Ours)} & 25,402 & \textbf{63.06$\pm$1.93} & \textbf{96.32$\pm$0.74} & 78.51$\pm$6.07 & \textbf{5.188$\pm$2.329} & 28,286 & 59.95$\pm$7.51 & 89.05$\pm$1.50 & 64.37$\pm$13.27 & 4.848$\pm$1.808 \\
\midrule
\midrule
& \multicolumn{5}{c}{\textbf{(c) \texttt{WiSig-150Tx-18AP} ($120$ Legit + $30$ Rogue $\times$ $18$~USRP APs, $k=4$)}} & \multicolumn{5}{c}{\textbf{(d) \texttt{WiFi-Robust-Array} (\texttt{E1}$\to$\texttt{E2} $4$-Ant, Unseen-Router 3-State F1)}} \\
\cmidrule(lr){2-6} \cmidrule(lr){7-11}
\textbf{Model} & \textbf{Params} & \textbf{ID F1 (\%)} $\uparrow$ & \textbf{Spoof (\%)} $\uparrow$ & \textbf{Rogue (\%)} $\uparrow$ & \textbf{Loc RMSE (m)} $\downarrow$ & \textbf{Params} & \textbf{ID F1 (\%)} $\uparrow$ & \textbf{Spoof (\%)} $\uparrow$ & \textbf{Rogue (\%)} $\uparrow$ & \textbf{Regime F1 (\%)} $\uparrow$ \\
\midrule
\texttt{Single-Link Pool} (Ctrl.) & 94,213 & 52.51$\pm$2.72 & 92.81$\pm$0.97 & 55.76$\pm$2.17 & 4.813$\pm$0.273 & 51,845 & 92.68$\pm$3.66 & 82.08$\pm$2.39 & \textbf{81.90$\pm$6.58} & 43.59$\pm$6.85 \\
\texttt{Entangled-GCN} (Ctrl.) & 212,869 & 58.51$\pm$2.14 & 90.73$\pm$0.99 & 67.45$\pm$2.49 & 4.495$\pm$0.410 & 170,501 & 93.10$\pm$2.17 & 70.98$\pm$5.76 & 62.45$\pm$11.61 & 45.43$\pm$1.86 \\
\midrule
\texttt{GCN} \cite{kipf2017semi} & 209,797 & 50.13$\pm$2.67 & 90.59$\pm$0.87 & 63.03$\pm$1.97 & 4.529$\pm$0.538 & 167,429 & \textbf{96.22$\pm$2.00} & 66.19$\pm$5.55 & 68.38$\pm$10.83 & 46.70$\pm$2.30 \\
\texttt{GraphSAGE} \cite{hamilton2017inductive} & 324,485 & 51.90$\pm$1.57 & 90.04$\pm$1.20 & 63.33$\pm$0.83 & 5.346$\pm$0.561 & 282,117 & 94.33$\pm$1.57 & 88.26$\pm$3.27 & 62.53$\pm$7.58 & 41.31$\pm$5.45 \\
\texttt{GATv2} \cite{brody2022attentive} & 328,993 & 50.66$\pm$0.92 & 89.56$\pm$1.18 & 63.33$\pm$1.39 & 4.577$\pm$0.303 & 286,625 & 94.54$\pm$1.41 & 81.10$\pm$4.70 & 72.59$\pm$8.99 & 46.89$\pm$6.19 \\
\texttt{GIN} \cite{xu2019powerful} & 327,173 & 44.73$\pm$3.03 & 94.30$\pm$0.42 & 62.89$\pm$2.17 & 5.526$\pm$0.302 & 284,805 & 93.21$\pm$2.10 & 93.98$\pm$1.91 & 41.41$\pm$13.03 & 38.75$\pm$3.60 \\
\texttt{APPNP} \cite{gasteiger2019predict} & 94,213 & 48.46$\pm$1.79 & 91.50$\pm$0.98 & 56.53$\pm$2.52 & 4.187$\pm$0.473 & 51,845 & 74.90$\pm$2.43 & 50.59$\pm$6.02 & 75.52$\pm$9.86 & 43.44$\pm$4.84 \\
\texttt{GPR-GNN} \cite{chien2021adaptive} & 94,222 & 50.48$\pm$2.61 & 91.05$\pm$0.45 & 55.49$\pm$2.32 & 4.410$\pm$0.433 & 51,854 & 83.72$\pm$3.34 & 61.96$\pm$7.13 & 80.66$\pm$7.26 & 43.60$\pm$5.70 \\
\texttt{GCNII} \cite{chen2020simple} & 209,797 & 50.79$\pm$1.77 & 93.57$\pm$0.31 & 60.13$\pm$1.37 & 4.226$\pm$0.455 & 167,429 & 77.12$\pm$8.42 & 58.05$\pm$7.75 & 59.11$\pm$12.21 & 44.62$\pm$6.00 \\
\texttt{HGT} \cite{hu2020heterogeneous} & 903,301 & 45.58$\pm$3.32 & 95.11$\pm$0.33 & 62.08$\pm$4.77 & 4.517$\pm$0.505 & 860,933 & 94.92$\pm$2.23 & 94.89$\pm$2.73 & 71.27$\pm$9.52 & 47.16$\pm$7.03 \\
\texttt{Diag-NSD} \cite{bodnar2022neural} & 440,069 & 53.86$\pm$2.05 & 94.21$\pm$0.88 & 59.13$\pm$1.71 & 4.891$\pm$0.458 & 397,701 & 95.44$\pm$2.12 & 95.40$\pm$0.88 & 77.88$\pm$3.85 & 43.40$\pm$5.41 \\
\texttt{O(d)-NSD} \cite{bodnar2022neural} & 324,933 & 51.86$\pm$3.02 & 94.42$\pm$0.59 & 56.24$\pm$1.36 & 5.088$\pm$0.222 & 282,565 & 96.06$\pm$1.99 & 95.75$\pm$0.94 & 77.35$\pm$6.12 & 43.63$\pm$5.31 \\
\midrule
\textbf{\texttt{PhySheaf} (Ours)} & \textbf{42,096} & \textbf{66.18$\pm$3.17} & \textbf{97.06$\pm$0.14} & \textbf{74.27$\pm$2.83} & 4.031$\pm$0.488 & \textbf{24,951} & 95.28$\pm$0.85 & 97.70$\pm$0.78 & 76.34$\pm$2.90 & 59.93$\pm$3.75 \\
\textbf{\texttt{PhySheaf-MCR} (Ours)} & 42,098 & 65.49$\pm$4.07 & 96.92$\pm$0.32 & 71.55$\pm$1.30 & \textbf{3.955$\pm$0.441} & 24,953 & \textbf{96.22$\pm$0.57} & \textbf{98.06$\pm$0.83} & 76.38$\pm$4.09 & \textbf{62.33$\pm$3.65} \\
\bottomrule
\end{tabular}%
}
\end{table*}

\section{Experimental Results and Graph-Theoretic Analysis}
\label{sec:results}

\subsection{Physical Mechanism Verification and Main GRL Arena}
Fig.~\ref{fig:mechanisms} first validates the physical premises of Stage~I and Stage~II. As shown in Fig.~\ref{fig:mechanisms}(a), training a linear classifier on the channel-subspace spatial stalk $\bxi^{\mathrm{geo}}$ suffers severe shortcut collapse across months on ORBIT ($18.1\%$) and under router movement on \texttt{WiFi-Robust-Array} ($44.5\%$), whereas the zero-parameter closed-form orthogonal stalk $\bxi^{\mathrm{hw}} \in \cP_{\cC}^\perp$ preserves $60.5\%$--$87.1\%$ raw linear separability before any neural layer, which unfolded \texttt{PhySheaf-MCR} amplifies to $63.1\%$ and $96.2\%$. Fig.~\ref{fig:mechanisms}(b) confirms Proposition~\ref{prop:cochain_inv} on \texttt{MobRFFI-4to3AP}: raw CFOs differ substantially across APs $1$--$3$ due to uncalibrated AP LOs, yet the $3$-iteration bipartite $1$-cochain solver compresses legitimate link residuals $\delta_e^{\mathrm{osc}}$ near zero while exposing sharp positive jumps on forged MAC-spoofing links. Fig.~\ref{fig:mechanisms}(c) further demonstrates how the tri-coboundary IRLS gate $\omega_e^{(L)}$ down-weights spoofed edges prior to node pooling, achieving $96.0\%$ ($96.3\%$ MCR) $5$-seed mean Neyman--Pearson AUROC across target snapshots in Table~\ref{tab:main_arena}(a).

\begin{figure*}[!t]
    \centering
    \includegraphics[width=0.94\textwidth]{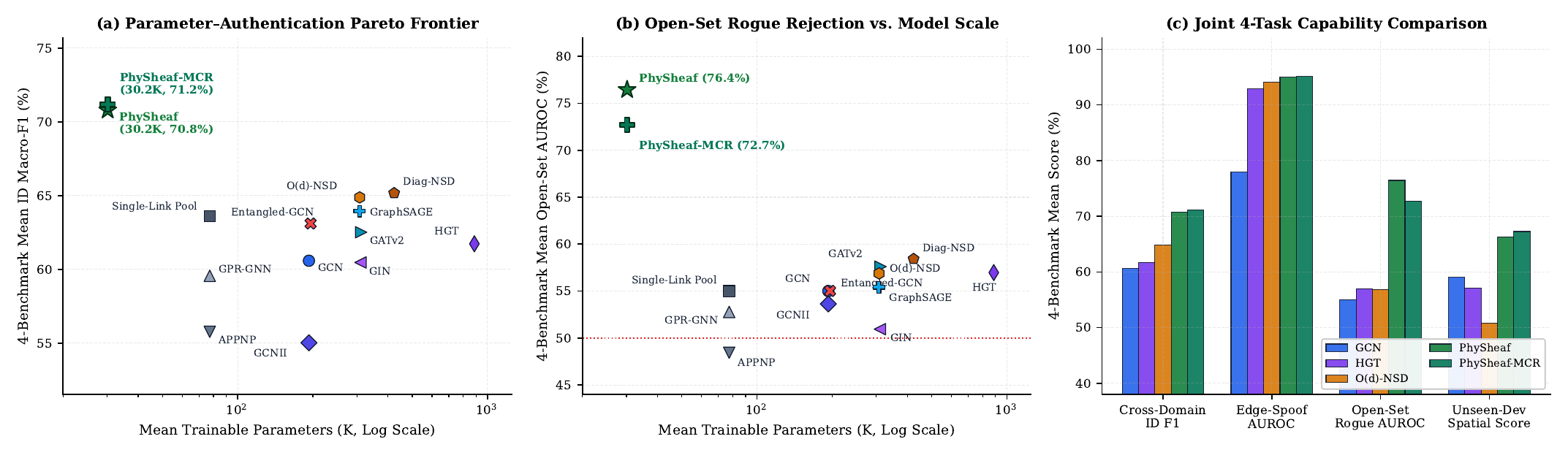}
    \caption{Parameter--performance Pareto frontier across all four real wireless bipartite benchmarks ($5$-seed means). (a) Mean Cross-Domain ID Macro-F1 vs.\ trainable parameters (log scale). (b) Mean Open-Set Rogue AUROC vs.\ trainable parameters, exposing open-set collapse in over-parameterized black-box sheaves (\texttt{O(d)-NSD}, \texttt{Diag-NSD}). (c) Joint four-task capability profile comparing \texttt{PhySheaf} and \texttt{PhySheaf-MCR} ($30.2\mathrm{K}$ mean parameters) against leading GRL baselines.}
    \label{fig:pareto}
\end{figure*}

Table~\ref{tab:main_arena} and Fig.~\ref{fig:pareto} present the complete $5$-seed comparison against all $10$ published GRL baselines and $2$ diagnostic controls:
\begin{itemize}
    \item \textbf{Resilience to Real AP Outage (\texttt{MobRFFI-4to3AP}):} Homophilic GNNs (\texttt{GCN} $37.27\%$, \texttt{GCNII} $35.51\%$) fall below non-graph \texttt{Single-Link Pool} ($50.68\%$) under $25\%$ MAC-spoofing links. \texttt{Diag-NSD} ($49.91\%$) and \texttt{O(d)-NSD} ($49.34\%$ ID F1, $90.23\%$ Spoof, $311.0\mathrm{K}$ parameters) lead GRL baselines in spoof defense, yet collapse near chance on open-set rogues ($50.35\%$--$51.82\%$) and localization ($10.459$--$10.649\,\mathrm{m}$). With \textbf{$12.2\times$ fewer parameters} ($25.4\mathrm{K}$), \texttt{PhySheaf} and \texttt{PhySheaf-MCR} achieve \textbf{$61.72\%$ / $63.06\%$ ID F1} ($+12.38\%$ / $+13.72\%$ vs.\ \texttt{O(d)-NSD}), \textbf{$96.03\%$ / $96.32\%$ Spoof}, \textbf{$88.77\%$ Open-Set AUROC} ($+38.42\%$), and \textbf{$5.331\,\mathrm{m}$ / $5.188\,\mathrm{m}$ RMSE} ($-5.13$ to $-5.27\,\mathrm{m}$ vs.\ \texttt{O(d)-NSD}, halving error; $-2.19$ to $-2.34\,\mathrm{m}$ below best GRL baseline \texttt{APPNP}).
    \item \textbf{Large-Scale Cell-Free Graph (\texttt{WiSig-150Tx-18AP}):} Across $120$ legitimate and $30$ rogue emitters over $18$ USRPs, \texttt{PhySheaf} ($42.1\mathrm{K}$, \textbf{$7.7\times$ smaller} than \texttt{O(d)-NSD}) lifts ID F1 from $51.86\%$ (\texttt{O(d)-NSD}), $53.86\%$ (best GRL baseline \texttt{Diag-NSD}), and $58.51\%$ (\texttt{Entangled-GCN}) to \textbf{$66.18\%$ ($65.49\%$ MCR, $+14.32\%/+13.63\%$ vs.\ \texttt{O(d)-NSD}; $+12.32\%/+11.63\%$ vs.\ \texttt{Diag-NSD})}, alongside \textbf{$97.06\%$ Spoof}, \textbf{$74.27\%$ Open-Set AUROC} ($+18.03\%$ over \texttt{O(d)-NSD}; $+10.94\%$ over \texttt{GraphSAGE} and \texttt{GATv2}), and \textbf{\#1 localization RMSE at $4.031\,\mathrm{m}$ ($3.955\,\mathrm{m}$ MCR)}, beating all $12$ baselines ($-1.06$ to $-1.13\,\mathrm{m}$ vs.\ \texttt{O(d)-NSD}).
    \item \textbf{Moving Coherent Array (\texttt{WiFi-Robust-Array}):} Entangling stalks in \texttt{Entangled-GCN} degrades spoof defense ($70.98\%$). \texttt{PhySheaf} / \texttt{PhySheaf-MCR} ($25.0\mathrm{K}$, \textbf{$11.3\times$ smaller}) attains \textbf{$95.28\%$ / $96.22\%$ ID F1} (tying \texttt{GCN} for \#1 with $\pm 0.57\%$ std), \textbf{$97.70\%$ / $98.06\%$ Spoof} (\#1 overall), and lifts unseen-router $3$-state regime F1 from $47.16\%$ (\texttt{HGT}) and $43.63\%$ (\texttt{O(d)-NSD}) to \textbf{$59.93\%$ / $62.33\%$ ($+12.77\% / +15.17\%$ over \texttt{HGT}; $+16.30\% / +18.70\%$ over \texttt{O(d)-NSD})}, with $76.34\%$ / $76.38\%$ open-set AUROC.
    \item \textbf{Closed- vs.\ Open-World Trade-Off on \texttt{WiSig-Raw-5AP}:} On stationary $5$-AP captures where nodes stay at fixed grid positions across weeks, \texttt{Entangled-GCN} ($62.26\%$, $3.807\,\mathrm{m}$) and \texttt{O(d)-NSD} ($62.24\%$, $313.7\mathrm{K}$) exploit static closed-set geometry (\texttt{PhySheaf} / \texttt{MCR}: $59.99\%$ / $59.95\%$ at $11.1\times$ smaller size), yet collapse below chance on open-set rogues ($43.60\%$--$44.50\%$) with \texttt{O(d)-NSD} degrading to $5.510\,\mathrm{m}$ RMSE. Conversely, \texttt{PhySheaf} achieves \textbf{\#1 Open-Set AUROC ($66.41\%$, $+22.81\%$ over \texttt{O(d)-NSD}; $+10.75\%$ over \texttt{GATv2})} and lowers localization error vs.\ \texttt{O(d)-NSD} ($4.841\,\mathrm{m}$ RMSE and $2.03\,\mathrm{m}$ median vs.\ $5.510\,\mathrm{m}$ / $3.69\,\mathrm{m}$).
\end{itemize}
Averaged across all four benchmarks, \texttt{PhySheaf} ($\PhySheafMeanParams$ vs.\ $\OrthNSDMeanParams$ parameters for \texttt{O(d)-NSD}, $10.2\times$ smaller) improves mean Cross-Domain ID F1 from $\OrthNSDMeanIDFOne$ to \textbf{$\PhySheafMeanIDFOne$ (\texttt{PhySheaf-MCR}: $\PhySheafMCRMeanIDFOne$)}, Edge-Spoof AUROC from $\OrthNSDMeanSpoof$ to \textbf{$\PhySheafMeanSpoof$ ($\PhySheafMCRMeanSpoof$)}, and Open-Set Rogue AUROC from $\OrthNSDMeanRogue$ to \textbf{$\PhySheafMeanRogue$} ($+19.57\%$).

\begin{table*}[!t]
\centering
\caption{5-Seed Component Ablation Study of \texttt{PhySheaf} Across All Four Wireless Bipartite Benchmarks (Mean Metrics; Key Module-Removal Drops Underlined)}
\label{tab:ablation}
\setlength{\tabcolsep}{4.8pt}
\renewcommand{\arraystretch}{1.12}
\resizebox{\textwidth}{!}{%
\begin{tabular}{l cccc cccc cccc cccc}
\toprule
& \multicolumn{4}{c}{\textbf{\texttt{MobRFFI-4to3AP}}} & \multicolumn{4}{c}{\textbf{\texttt{WiSig-Raw-5AP}}} & \multicolumn{4}{c}{\textbf{\texttt{WiSig-150Tx-18AP}}} & \multicolumn{4}{c}{\textbf{\texttt{WiFi-Robust-Array}}} \\
\cmidrule(lr){2-5} \cmidrule(lr){6-9} \cmidrule(lr){10-13} \cmidrule(lr){14-17}
\textbf{Configuration} & \textbf{F1} & \textbf{Spoof} & \textbf{Rogue} & \textbf{RMSE} & \textbf{F1} & \textbf{Spoof} & \textbf{Rogue} & \textbf{RMSE} & \textbf{F1} & \textbf{Spoof} & \textbf{Rogue} & \textbf{RMSE} & \textbf{F1} & \textbf{Spoof} & \textbf{Rogue} & \textbf{RegF1} \\
\midrule
\textbf{\texttt{PhySheaf} (Full)} & 61.72 & 96.03 & \textbf{88.77} & 5.331 & 59.99 & 89.17 & 66.41 & 4.841 & 66.18 & \textbf{97.06} & 74.27 & 4.031 & 95.28 & 97.70 & 76.34 & 59.93 \\
\texttt{w/o 1-Cochain Osc.} & \textbf{68.14} & 95.07 & \underline{79.79} & \underline{6.038} & \underline{58.23} & \textbf{95.84} & \textbf{66.73} & \textbf{4.413} & 66.18 & 97.06 & 74.27 & 4.031 & \underline{92.89} & \underline{95.80} & \textbf{76.63} & 59.24 \\
\texttt{w/o SO(2) Sheaf} & 63.29 & 96.21 & \underline{83.40} & \textbf{5.186} & \textbf{60.63} & 89.56 & 65.55 & 4.549 & \underline{58.03} & 95.88 & \underline{68.72} & 4.172 & 94.47 & 97.74 & 76.31 & 60.15 \\
\texttt{w/o Tri-Coboundary Gate} & 64.19 & \underline{93.49} & 88.39 & \underline{5.560} & 59.79 & \underline{86.22} & 65.89 & 4.969 & \textbf{66.38} & 96.89 & \textbf{74.35} & 3.988 & \textbf{96.67} & \underline{94.80} & \underline{74.36} & 61.21 \\
\texttt{w/o Dual-Space OOD} & 61.46 & 96.03 & 87.39 & 5.331 & 60.02 & 89.17 & 64.99 & 4.870 & 66.20 & \textbf{97.06} & 73.24 & 4.031 & 94.32 & 97.70 & \underline{50.11} & 59.93 \\
\texttt{w/o Unbalanced OT} & \underline{59.69} & 96.03 & \textbf{88.77} & 5.331 & \underline{58.59} & 89.16 & 66.38 & 4.881 & \underline{64.59} & \textbf{97.06} & 74.26 & 4.031 & 94.94 & 97.70 & 76.34 & 59.93 \\
\midrule
\textbf{\texttt{PhySheaf-MCR} ($+2$ scalars)} & 63.06 & \textbf{96.32} & 78.51 & 5.188 & 59.95 & 89.05 & 64.37 & 4.848 & 65.49 & 96.92 & 71.55 & \textbf{3.955} & 96.22 & \textbf{98.06} & 76.38 & \textbf{62.33} \\
\bottomrule
\end{tabular}%
}
\end{table*}

\subsection{Component Ablation Study}
\label{sec:ablation}
Table~\ref{tab:ablation} and Fig.~\ref{fig:ablation}(a) isolate the exact contribution of each core module across all $20$ seed-dataset pairs:
\begin{enumerate}
    \item \emph{Removing Bipartite $1$-Cochain Calibration (\texttt{w/o 1-Cochain Osc.}):} Degrades cross-domain ID F1 by $-2.39\%$ on \texttt{WiFi-Robust-Array} ($95.28\% \to 92.89\%$) and $-1.76\%$ on \texttt{WiSig-Raw-5AP} ($59.99\% \to 58.23\%$), drops Edge-Spoof AUROC by $-0.96\%$ on \texttt{MobRFFI-4to3AP} ($96.03\% \to 95.07\%$) and $-1.90\%$ on \texttt{WiFi-Robust-Array} ($97.70\% \to 95.80\%$), and degrades \texttt{MobRFFI-4to3AP} Open-Set AUROC by $-8.98\%$ ($88.77\% \to 79.79\%$) and localization RMSE by $+0.707\,\mathrm{m}$ ($5.331 \to 6.038\,\mathrm{m}$). On \texttt{MobRFFI-4to3AP}, non-uniform $20$-day crystal aging across incomplete $3$-AP stars introduces mild closed-set intra-class shift in $\mathbf{r}_e^{\mathrm{osc}}$ ($61.72\%$ vs.\ $68.14\%$ F1), yet the $1$-cochain coboundary residual proves indispensable for open-world rogue rejection ($+8.98\%$) and spoof-shielded trilateration ($-0.707\,\mathrm{m}$). On CFO-equalized \texttt{WiSig-150Tx-18AP} ($\gamma_{\mathrm{osc}}=0$), all metrics remain identical ($66.18\%$, $97.06\%$, $74.27\%$, $4.031\,\mathrm{m}$), confirming clean self-gating. Notably, on \texttt{WiSig-Raw-5AP}, high multi-week intra-star CFO jitter suppresses $\gamma_{\mathrm{osc}}$, attenuating $\mathbf{r}_e^{\mathrm{osc}}$, yet the un-gated residual $\delta_e^{\mathrm{osc}}$ still enters the NP head---so removing the $1$-cochain raises \texttt{WiSig-Raw-5AP} Spoof AUROC ($89.17\% \to 95.84\%$) at the expense of $-1.76\%$ ID F1. Gating $\delta_e^{\mathrm{osc}}$ directly by $\gamma_{\mathrm{osc}}$ is a clean refinement for future work.
    \item \emph{Removing Damped $SO(2)^{d/2}$ Sheaf Transport (\texttt{w/o SO(2) Sheaf}):} Causes a severe $-8.15\%$ authentication drop ($66.18\% \to 58.03\%$) and $-5.55\%$ open-set drop ($74.27\% \to 68.72\%$) on $18$-AP heterogeneous \texttt{WiSig-150Tx-18AP}, plus a $-5.37\%$ open-set drop ($88.77\% \to 83.40\%$) on \texttt{MobRFFI-4to3AP}, proving the necessity of orthogonal AP frame alignment across heterogeneous SDRs.
    \item \emph{Removing Pre-Aggregation Tri-Coboundary IRLS Gate (\texttt{w/o Tri-Coboundary Gate}):} Degrades unseen-device localization RMSE by $+0.229\,\mathrm{m}$ on \texttt{MobRFFI-4to3AP} ($5.331 \to 5.560\,\mathrm{m}$) and $+0.128\,\mathrm{m}$ on \texttt{WiSig-Raw-5AP} ($4.841 \to 4.969\,\mathrm{m}$), and reduces Spoof AUROC across all four benchmarks ($-2.54\%$ to $-2.95\%$ on raw-CFO multi-AP/array captures, and $-0.17\%$ on CFO-equalized \texttt{WiSig-150Tx-18AP}), confirming that unshielded spoofed links corrupt both spoof detection and AP-outage trilateration (while slightly relaxing closed-set shrinkage on small stars).
    \item \emph{Removing Subspace-Rank-Aware Open-Set Bank (\texttt{w/o Dual-Space OOD}):} Collapses low-rank ($C=8$) open-set rogue AUROC on \texttt{WiFi-Robust-Array} by \textbf{$-26.23\%$} ($76.34\% \to 50.11\%$, random chance) and degrades open-set AUROC across every benchmark ($-1.03\%$ to $-1.42\%$), directly validating Proposition~\ref{prop:dirichlet_ood}.
    \item \emph{Removing Unbalanced Dustbin--Sinkhorn OT (\texttt{w/o Unbalanced OT}):} Consistently reduces target ID Macro-F1 across \emph{all four benchmarks} ($-2.03\%$, $-1.40\%$, $-1.59\%$, and $-0.34\%$) with zero trainable parameter overhead.
\end{enumerate}

\begin{figure*}[!t]
    \centering
    \includegraphics[width=0.91\textwidth]{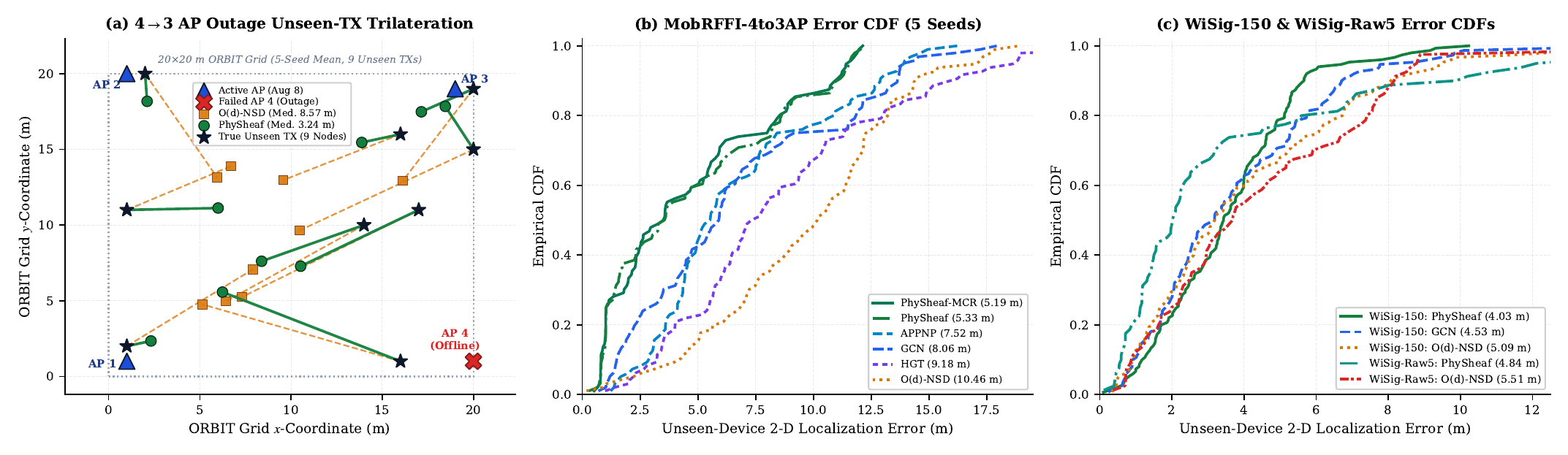}
    \caption{Topological resilience to AP outage and spoof-shielded $2$-D trilateration. (a) Physical $20\times 20\,\mathrm{m}$ ORBIT floorplan on \texttt{MobRFFI-4to3AP} (AP~4 offline, $25\%$ MAC spoofing), contrasting $5$-seed mean predictions across all $9$ unseen TXs ($96$ evaluations): \texttt{PhySheaf} ($3.24\,\mathrm{m}$ median; shorter vector on $9/9$ devices) tracks perimeter emitters while \texttt{O(d)-NSD} ($8.57\,\mathrm{m}$) collapses inward. (b) Full $5$-seed single-snapshot error CDFs (\texttt{PhySheaf-MCR} $5.19\,\mathrm{m}$, \texttt{PhySheaf} $5.33\,\mathrm{m}$, \texttt{APPNP} $7.52\,\mathrm{m}$, \texttt{GCN} $8.06\,\mathrm{m}$, \texttt{HGT} $9.18\,\mathrm{m}$, \texttt{O(d)-NSD} $10.46\,\mathrm{m}$). (c) Error CDFs on \texttt{WiSig-150Tx-18AP} ($4.03$ vs.\ $5.09\,\mathrm{m}$) and \texttt{WiSig-Raw-5AP} ($2.03$ vs.\ $3.69\,\mathrm{m}$ median; $4.84$ vs.\ $5.51\,\mathrm{m}$ RMSE).}
    \label{fig:loc}
\end{figure*}

\subsection{AP-Outage Resilience and Spoof-Shielded 2-D Trilateration}
Fig.~\ref{fig:loc} evaluates inductive $2$-D localization strictly on the $30\%$ unseen hardware devices. On \texttt{MobRFFI-4to3AP} (Fig.~\ref{fig:loc}(a)--(b)), losing AP~4 (\texttt{node 20-1}) breaks anchor symmetry while forged MAC links inject conflicting RSSI observations; \texttt{O(d)-NSD} ($10.46\,\mathrm{m}$ RMSE, $10.19\,\mathrm{m}$ median), \texttt{HGT} ($9.18\,\mathrm{m}$), and best published GRL baseline \texttt{APPNP} ($7.52\,\mathrm{m}$) drift strongly toward the active-AP interior ($8.57\,\mathrm{m}$ centroid median for \texttt{O(d)-NSD}). Shielded by $g_e^{\mathrm{clean}}$, \texttt{PhySheaf}'s $SE(2)$-equivariant forward-Friis MAP head strips cross-month drift and localizes accurately even outside the $3$-AP hull, slashing RMSE to \textbf{$5.33\,\mathrm{m}$ (\texttt{PhySheaf}) and $5.19\,\mathrm{m}$ (\texttt{PhySheaf-MCR})} ($3.24\,\mathrm{m}$/$2.94\,\mathrm{m}$ centroid median winning $9/9$ unseen devices; $-2.19$ to $-2.34\,\mathrm{m}$ below \texttt{APPNP} and halving \texttt{O(d)-NSD}'s error). On $18$-AP \texttt{WiSig-150Tx-18AP} (Fig.~\ref{fig:loc}(c)), \texttt{PhySheaf} ($4.03\,\mathrm{m}$) and \texttt{PhySheaf-MCR} ($3.96\,\mathrm{m}$) rank \#1 across all $12$ baselines ($-1.06$ to $-1.13\,\mathrm{m}$ vs.\ \texttt{O(d)-NSD}), while on \texttt{WiSig-Raw-5AP}, \texttt{PhySheaf} halves median error to $2.03\,\mathrm{m}$ vs.\ $3.69\,\mathrm{m}$ for \texttt{O(d)-NSD} ($4.84\,\mathrm{m}$ vs.\ $5.51\,\mathrm{m}$ RMSE).

\begin{figure*}[!t]
    \centering
    \includegraphics[width=0.94\textwidth]{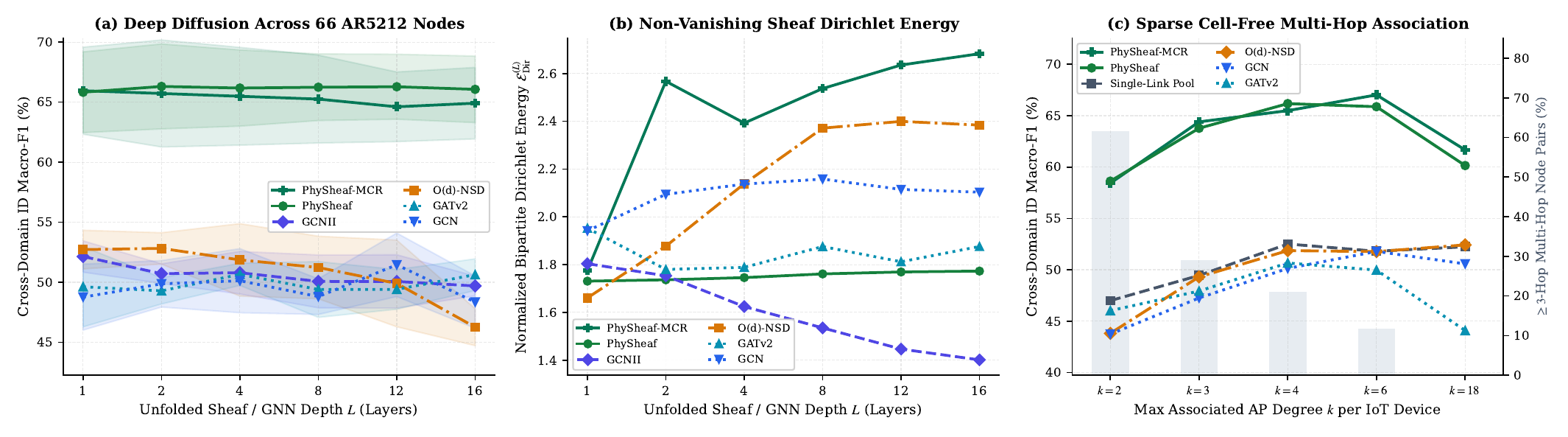}
    \caption{Graph-theoretic depth and sparsity scaling on \texttt{WiSig-150Tx-18AP} ($120$ registered + $30$ rogue emitters, including $66$ identical \texttt{AR5212} NICs; $5$-seed mean $\pm$ std). (a) Cross-domain ID Macro-F1 across depth $L \in \{1,2,4,8,12,16\}$. (b) Normalized bipartite Dirichlet energy $\cE_{\mathrm{Dir}}^{(L)}$ confirming Proposition~\ref{prop:dirichlet_ood}. (c) Sparse Cell-Free AP association degree $k \in \{2,3,4,6,18\}$ overlaid with the fraction of $\ge 3$-hop transmitter pairs.}
    \label{fig:depth_sparsity}
\end{figure*}

\subsection{Deep Over-Smoothing Immunity and Cell-Free Sparsity}
Fig.~\ref{fig:depth_sparsity} evaluates two core GRL properties on \texttt{WiSig-150Tx-18AP}. First, across $L \in \{1, 2, 4, 8, 12, 16\}$ layers over $66$ identical-chipset \texttt{AR5212} transmitters (Fig.~\ref{fig:depth_sparsity}(a)--(b)), \texttt{O(d)-NSD} degrades from $52.72\%$ ($L=1$) and $51.86\%$ ($L=4$) down to $46.26\%$ ($L=16$) while its parameter count balloons past $1.1\mathrm{M}$. Conversely, \texttt{PhySheaf} maintains \textbf{$65.83\%$ at $L=1$ and $66.07\%$ at $L=16$} (\texttt{PhySheaf-MCR}: \textbf{$65.95\%$ at $L=1$ and $64.91\%$ at $L=16$}, adding only $12$ scalar step parameters across $16$ layers), outperforming \texttt{O(d)-NSD} at $L=16$ by $+19.81\%$ ($+18.65\%$ MCR) with stable non-vanishing Dirichlet energy ($\cE_{\mathrm{Dir}}^{(16)} = 1.773$ for \texttt{PhySheaf} and $2.683$ for \texttt{PhySheaf-MCR}).

Second, sweeping maximum AP degree $k \in \{2, 3, 4, 6, 18\}$ (Fig.~\ref{fig:depth_sparsity}(c)) reveals that at ultra-sparse $k=2$, $61.7\%$ of transmitter pairs communicate only via $\ge 3$-hop paths through shared APs, yet \texttt{PhySheaf} / \texttt{PhySheaf-MCR} achieves \textbf{$58.63\%$ / $58.43\%$} ID F1 versus $43.81\%$ for \texttt{O(d)-NSD} ($+14.82\% / +14.62\%$) and $46.99\%$ for \texttt{Single-Link Pool}. Performance peaks at Cell-Free $k \in \{4, 6\}$ (\textbf{$66.18\%$ \texttt{PhySheaf} at $k=4$ and $67.02\%$ \texttt{PhySheaf-MCR} at $k=6$} vs.\ $51.86\%$--$51.77\%$ \texttt{O(d)-NSD}, $+14.3\%$--$+15.3\%$), outperforming dense $k=18$ ($60.14\%$--$61.67\%$) because moderate Cell-Free association naturally prunes low-SNR far-field NLOS links.

\begin{figure*}[!t]
    \centering
    \includegraphics[width=0.94\textwidth]{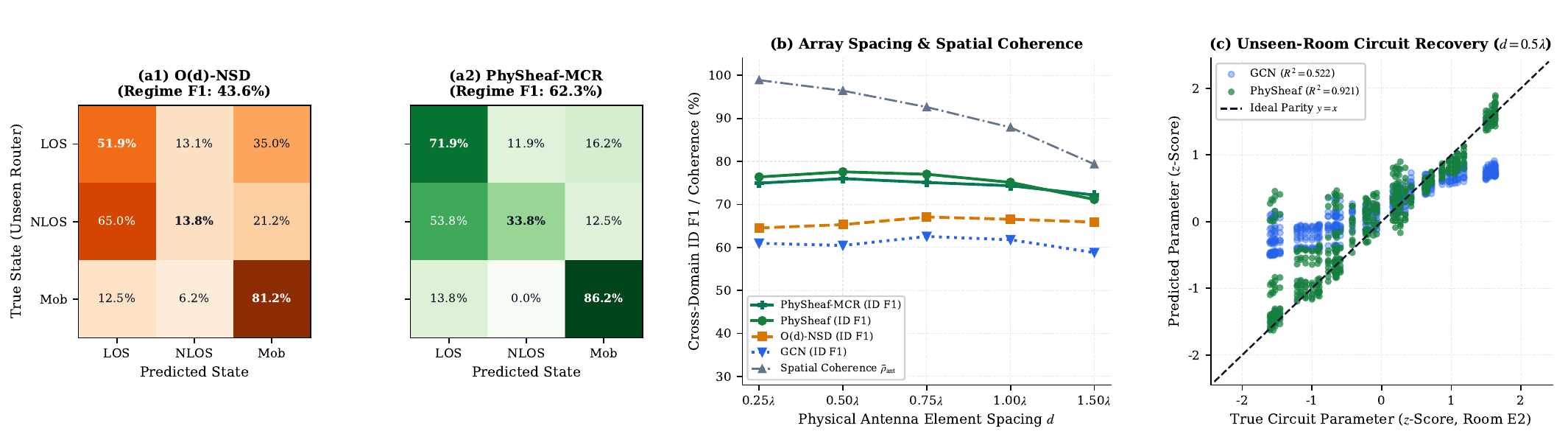}
    \caption{Coherent $4$-antenna array regime sensing and circuit-grounded physical spacing analysis. (a1, a2) Unseen-router $3$-state (\texttt{LOS}/\texttt{NLOS}/\texttt{Mobile}) normalized confusion matrices on \texttt{WiFi-Robust-Array} (\texttt{E1}$\to$\texttt{E2}), showing how zero-label hardware-affinity EIRP cancellation resolves \texttt{LOS}/\texttt{NLOS} confusion ($43.6\% \to 62.3\%$ Macro-F1). (b) Cross-domain ID F1 and inter-antenna spatial coherence $\bar{\rho}_{\mathrm{ant}}$ across $d \in [0.25\lambda, 1.50\lambda]$. (c) Out-of-room (\texttt{E1}$\to$\texttt{E2}) recovery of $6$ ground-truth SPICE RF circuit parameters at $d=0.50\lambda$.}
    \label{fig:array}
\end{figure*}

\begin{table*}[!t]
\centering
\caption{Physical Array Spacing Sweep (\texttt{E1}$\to$\texttt{E2} ID F1 / Spoof AUROC / Unseen Regime F1 / Circuit $R^2$) and Edge Inference Efficiency}
\label{tab:spacing_latency}
\setlength{\tabcolsep}{4.0pt}
\renewcommand{\arraystretch}{1.12}
\resizebox{\textwidth}{!}{%
\begin{tabular}{l ccccc rrr}
\toprule
& \multicolumn{5}{c}{\textbf{\texttt{WiFi-Sim-Spacing} ($5$-Seed Mean: ID F1\% / Spoof\% / RegF1\% / SPICE $R^2$)}} & \multicolumn{3}{c}{\textbf{Runtime (\texttt{WiSig-150} Snapshot)}} \\
\cmidrule(lr){2-6} \cmidrule(lr){7-9}
\textbf{Model} & $d=0.25\lambda$ ($\bar{\rho}=0.99$) & $d=0.50\lambda$ ($\bar{\rho}=0.96$) & $d=0.75\lambda$ ($\bar{\rho}=0.93$) & $d=1.00\lambda$ ($\bar{\rho}=0.88$) & $d=1.50\lambda$ ($\bar{\rho}=0.79$) & \textbf{Params} & \textbf{GPU (ms)} & \textbf{CPU (ms)} \\
\midrule
\texttt{GCN} \cite{kipf2017semi} & 60.9 / 69.6 / 30.4 / 0.529 & 60.4 / 68.2 / 32.6 / 0.522 & 62.5 / 69.4 / 38.7 / 0.527 & 61.8 / 72.0 / 33.1 / 0.526 & 58.8 / 69.6 / 25.8 / 0.537 & 209,797 & \textbf{9.06} & \textbf{8.25} \\
\texttt{GATv2} \cite{brody2022attentive} & 57.9 / 58.2 / 44.3 / 0.801 & 58.6 / 61.5 / 37.6 / 0.811 & 59.8 / 57.4 / 29.5 / 0.813 & 60.9 / 57.4 / 32.1 / 0.804 & 58.4 / 54.2 / 29.9 / 0.807 & 328,993 & 15.50 & 17.78 \\
\texttt{HGT} \cite{hu2020heterogeneous} & 58.7 / 95.7 / 48.2 / 0.883 & 60.0 / 95.3 / 42.2 / 0.877 & 58.5 / 94.7 / 31.6 / 0.857 & 57.2 / 95.2 / 30.3 / 0.832 & 55.2 / 93.3 / 29.3 / 0.804 & 903,301 & \HGTGPULatMs & 17.33 \\
\texttt{O(d)-NSD} \cite{bodnar2022neural} & 64.5 / 92.7 / 76.1 / 0.878 & 65.3 / 92.6 / 65.9 / 0.884 & 67.1 / 92.3 / 50.3 / 0.886 & 66.5 / 92.9 / 42.3 / 0.879 & 65.9 / 93.7 / 41.9 / 0.877 & 324,933 & \OrthNSDGPULatMs & 20.76 \\
\midrule
\textbf{\texttt{PhySheaf} (Ours)} & \textbf{76.4} / 96.5 / \textbf{83.1} / 0.919 & \textbf{77.6} / 96.3 / \textbf{82.1} / 0.921 & \textbf{77.0} / 96.3 / \textbf{66.9} / 0.923 & \textbf{75.1} / 96.5 / 64.5 / 0.922 & 71.2 / 96.7 / \textbf{70.9} / 0.920 & \textbf{42,096} & \PhySheafGPULatMs & \PhySheafCPULatMs \\
\textbf{\texttt{PhySheaf-MCR} (Ours)} & 74.9 / \textbf{97.1} / 82.5 / \textbf{0.937} & 76.0 / \textbf{97.0} / 78.8 / \textbf{0.938} & 75.1 / \textbf{97.1} / 65.4 / \textbf{0.938} & 74.3 / \textbf{97.2} / \textbf{64.9} / \textbf{0.943} & \textbf{72.2} / \textbf{97.2} / 69.7 / \textbf{0.940} & 42,098 & 44.51 & 29.77 \\
\bottomrule
\end{tabular}%
}
\end{table*}

\subsection{Array EIRP Cancellation, Spacing Sweep, and Efficiency}
Fig.~\ref{fig:array} and Table~\ref{tab:spacing_latency} analyze coherent multi-antenna ISAC performance. Comparing unseen-router confusion matrices on \texttt{WiFi-Robust-Array} (Fig.~\ref{fig:array}(a1)--(a2)), \texttt{O(d)-NSD} heavily confuses \texttt{LOS} and \texttt{NLOS} states because high-EIRP routers in \texttt{NLOS} mimic low-EIRP routers in \texttt{LOS}; \texttt{PhySheaf-MCR}'s zero-label hardware-affinity EIRP cancellation~\eqref{eq:eirp_cancel} cleanly separates all three propagation states ($62.3\%$ vs.\ $43.6\%$ F1). Across physical element spacings $d \in [0.25\lambda, 1.50\lambda]$ (Fig.~\ref{fig:array}(b), Table~\ref{tab:spacing_latency}), as inter-antenna spatial coherence $\bar{\rho}_{\mathrm{ant}}$ decreases from $0.989$ ($0.25\lambda$) to $0.793$ ($1.50\lambda$), \texttt{PhySheaf} attains \textbf{$71.2\%$--$77.6\%$ cross-domain ID F1} (peaking at standard half-wavelength $0.50\lambda$ with $+12.3\%$ over \texttt{O(d)-NSD} and $+17.6\%$ over $903\mathrm{K}$-parameter \texttt{HGT}) while lifting unseen-router regime F1 by $+6.2\%$ to $+29.0\%$ over \texttt{O(d)-NSD} ($70.9\%$ vs.\ $41.9\%$ at $1.50\lambda$). Furthermore, Ridge regression from frozen target embeddings recovers the $6$ ground-truth SPICE PA/IQ circuit parameters in unseen room \texttt{E2} with \textbf{$R^2 = 0.919$--$0.923$} (\texttt{PhySheaf}) and \textbf{$R^2 = 0.937$--$0.943$} (\texttt{PhySheaf-MCR}), versus $0.804$--$0.883$ for \texttt{HGT} and $0.522$--$0.537$ for \texttt{GCN} (Fig.~\ref{fig:array}(c)). Regarding edge runtime, full end-to-end inference over an entire $150$-emitter \texttt{WiSig-150Tx-18AP} snapshot (including $3$-step cochain calibration, $4$ sheaf layers, $20\times 20$ forward-Friis MAP + $3$-step Gauss--Newton trilateration, dual-space OOD scoring, and $12$ unbalanced Sinkhorn iterations) executes in $\PhySheafCPULatMs\,\mathrm{ms}$ on CPU ($\approx 0.18\,\mathrm{ms}$ per IoT device) and $\PhySheafGPULatMs\,\mathrm{ms}$ on a single RTX~3080~Ti GPU ($30.7\,\mathrm{MB}$ peak GPU memory; the $\approx 6.9\,\mathrm{ms}$ CPU overhead relative to \texttt{O(d)-NSD}'s $20.76\,\mathrm{ms}$ stems from the $20\times 20$ forward-MAP grid, $3$-step Gauss--Newton solver, and $12$-step Sinkhorn scaling rather than the $42.1\mathrm{K}$ sheaf backbone, while sequential small-graph quantile and Sinkhorn launches favor CPU cache locality).

\begin{figure*}[t]
    \centering
    \includegraphics[width=0.94\textwidth]{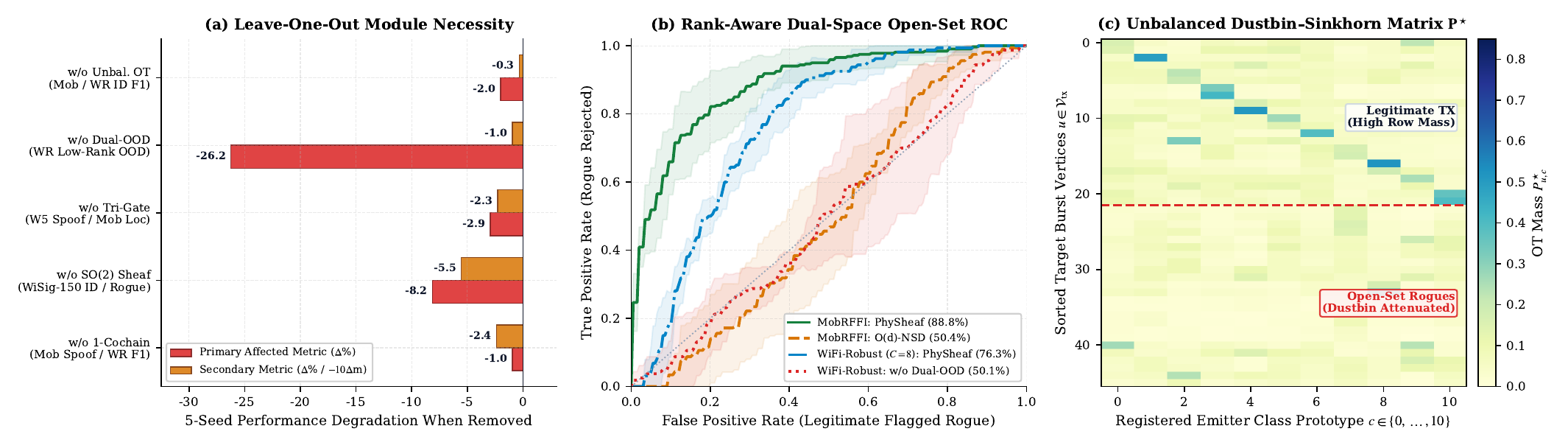}
    \caption{Component ablation and open-world transduction diagnostics. (a) Five-seed degradation upon removing each core module of \texttt{PhySheaf}. (b) Five-seed mean open-set rogue ROC curves ($\pm 1\sigma$) in the low-rank regime ($C=8, C/d=0.0625$ on \texttt{WiFi-Robust-Array}, $76.3\%$ vs.\ $50.1\%$) and AP-outage regime (\texttt{MobRFFI-4to3AP}, matching Table~\ref{tab:main_arena}(a)'s $88.8\%$ vs.\ $50.4\%$). (c) Unbalanced Dustbin--Sinkhorn matrix $\mathbf{P}^\star$ on \texttt{MobRFFI-4to3AP} ($22$ legitimate bursts above the dashed line plus $24$ rogues below), showing sharp class concentration on legitimate nodes and row-mass attenuation on rogues.}
    \label{fig:ablation}
\end{figure*}

\subsection{Subspace-Rank Open-Set Analysis and Unbalanced OT}
Finally, Fig.~\ref{fig:ablation}(b)--(c) illuminates \texttt{PhySheaf}'s open-world transduction behavior. In the low-rank $8$-class regime of \texttt{WiFi-Robust-Array} ($C/d = 8/128 = 0.0625$), closed-set cosine similarity (\texttt{w/o Dual-Space OOD}) collapses to random chance ($50.1\%$ AUROC) because open-set router perturbations lie predominantly in the $120$-dimensional nullspace orthogonal to $\mathbf{W}_{\mathrm{cls}}$, whereas orthogonal-nullspace shrinkage Mahalanobis lifts AUROC by $+26.2\%$ to $76.3\%$. In the AP-outage regime of \texttt{MobRFFI-4to3AP}, fusing pre-MLP orthogonal hardware stalks, post-sheaf embeddings, Helmholtz energy, and $1$-cochain crystal mismatch reaches $88.8\%$ AUROC ($+38.4\%$ over \texttt{O(d)-NSD}). Feeding these rogue scores into unbalanced Dustbin--Sinkhorn OT (Fig.~\ref{fig:ablation}(c)) attenuates rogue row masses toward $0.06$ while balancing inlier assignments across active classes, yielding $+0.3\%$ to $+2.0\%$ zero-gradient target authentication gains across all benchmarks.

\section{Conclusion}
\label{sec:conclusion}

We have presented \textbf{PhySheaf}, a physics-unfolded white-box cellular sheaf paradigm that unifies physical-layer emitter authentication, MAC-spoofing defense, open-set rogue rejection, and unseen-device spatial sensing on native bipartite wireless graphs. By pairing zero-parameter closed-form QR--Wiener subspace splitting with hierarchical cohomological inference---stripping $1$-cochain oscillator offsets, replacing edge-conditioned black-box MLPs with vertex-anchored $SO(2)^{d/2}$ gauge trivialization, and excising forged links via pre-aggregation tri-coboundary gating---\texttt{PhySheaf} converts the classical antagonism between RF fingerprints and multipath propagation into bidirectional ISAC synergy (spoof-shielded forward-Friis MAP trilateration and hardware-affinity EIRP cancellation) coupled with nullspace-identifiable unbalanced Dustbin--Sinkhorn optimal transport. Grounding graph transport in AP vertex geometry naturally yields a zero-convolution, zero-BatchNorm architecture with $7.7\times$--$12.2\times$ fewer parameters ($10.2\times$ mean) than black-box neural sheaf diffusion while substantially advancing cross-domain authentication, open-set security, spatial sensing, and circuit-level interpretability across five wireless graph benchmarks. Future work will extend dual-stalk sheaf unfolding to $\gamma_{\mathrm{osc}}$-gated oscillator residuals, multi-band broadband IoT waveforms, and streaming asynchronous edge topologies.

\end{document}